\documentclass{aastex631}

\shorttitle{DAMPE gamma-ray source catalog}
\shortauthors{DAMPE Collaboration}
\graphicspath{{./}{figures/}}

\begin{document}

\makeatletter
\def\frontmatter@finalspace{\vskip-4pt}
\def\frontmatter@authorformat{\small\parskip=0pt\scshape\vskip24pt\centering\baselineskip=13pt}
\makeatother

\title{The gamma-ray source catalog from ten years of DAMPE observations}

\author[0000-0003-2021-9205]{Francesca~Alemanno}
\affiliation{Dipartimento di Matematica e Fisica E. De Giorgi, Universit\`a del Salento, I-73100, Lecce, Italy}
\affiliation{Istituto Nazionale di Fisica Nucleare (INFN) - Sezione di Lecce, I-73100, Lecce, Italy}

\author{Qi~An}
\affiliation{State Key Laboratory of Particle Detection and Electronics, University of Science and Technology of China, Hefei 230026, China}
\affiliation{Department of Modern Physics, University of Science and Technology of China, Hefei 230026, China}

\author[0000-0001-8275-5738]{Philipp~Azzarello}
\affiliation{Department of Nuclear and Particle Physics, University of Geneva, CH-1211, Switzerland}

\author[0000-0003-0751-6731]{Felicia-Carla-Tiziana~Barbato}
\affiliation{Gran Sasso Science Institute (GSSI), Via Iacobucci 2, I-67100 L'Aquila, Italy}
\affiliation{Istituto Nazionale di Fisica Nucleare (INFN) - Laboratori Nazionali del Gran Sasso, I-67100 Assergi, L'Aquila, Italy}

\author[0000-0002-6530-3227]{Paolo~Bernardini}
\affiliation{Dipartimento di Matematica e Fisica E. De Giorgi, Universit\`a del Salento, I-73100, Lecce, Italy}
\affiliation{Istituto Nazionale di Fisica Nucleare (INFN) - Sezione di Lecce, I-73100, Lecce, Italy}

\author[0000-0002-5334-9754]{Xiao-Jun~Bi}
\affiliation{University of Chinese Academy of Sciences, Beijing 100049, China}
\affiliation{Particle Astrophysics Division, Institute of High Energy Physics, Chinese Academy of Sciences, Beijing 100049, China}

\author{Hugo-Valentin~Boutin}
\affiliation{Department of Nuclear and Particle Physics, University of Geneva, CH-1211, Switzerland}

\author{Claudio~Brugnoni}
\altaffiliation[]{Also at Institute of Physics, Ecole Polytechnique F\'{e}d\'{e}rale de Lausanne (EPFL), CH-1015 Lausanne, Switzerland}
\affiliation{Department of Nuclear and Particle Physics, University of Geneva, CH-1211, Switzerland}

\author[0000-0001-8822-5914]{Irene~Cagnoli}
\affiliation{Gran Sasso Science Institute (GSSI), Via Iacobucci 2, I-67100 L'Aquila, Italy}
\affiliation{Istituto Nazionale di Fisica Nucleare (INFN) - Laboratori Nazionali del Gran Sasso, I-67100 Assergi, L'Aquila, Italy}

\author[0000-0002-9940-3146]{Ming-Sheng~Cai}
\affiliation{Key Laboratory of Dark Matter and Space Astronomy, Purple Mountain Observatory, Chinese Academy of Sciences, Nanjing 210023, China}
\affiliation{School of Astronomy and Space Science, University of Science and Technology of China, Hefei 230026, China}

% ...

\collaboration{151}{(DAMPE Collaboration)}



\begin{abstract}

We present a catalog of gamma-ray sources in the 2\,GeV--814\,GeV range obtained with the DArk Matter Particle Explorer (DAMPE) from ten years of observation between January 2016 and January 2026, corresponding to 2803 days of effective exposure.
The catalog is the union of two analyses of the same data, a blind search driven by the local significance and an analysis seeded by the fourth Fermi-LAT catalog (4FGL-DR4). Of the 421 sources detected above a test statistic of 25, active galactic nuclei dominate the sample (312 sources, 74\%), followed by pulsars (70, 17\%) and supernova remnants or pulsar wind nebulae (16); only 14 sources remain unassociated.
Seventeen of the pulsars are confirmed independently by folding their photons with published ephemerides, the brightest reaching a cumulative H-test significance of $50\sigma$ at its best epoch.
Testing the spectra for curvature, 12 of the 366 sources whose Fermi-LAT spectrum is not a pure power law require a curved spectrum in the DAMPE data as well.
Eight of the twelve sources described by an extended 4FGL-DR4 template are significantly preferred to a point source at the same position; the morphology leaves the spectral shape unchanged but alters the significance of neighbors.

\end{abstract}




\section{Introduction} \label{sec:intro}

Gamma rays, the highest-energy photons in the electromagnetic spectrum, provide a unique window for exploring extreme astrophysical processes and indirect detection of dark matter~\citep{2021ApJS..256...12A}. 
Gamma rays with energies in the GeV to TeV range typically originate from particle acceleration or high-energy radiation mechanisms in compact objects, such as pulsar wind nebulae (PWN), active galactic nuclei (AGN), and shock-heated gas in supernova remnants (SNR). 
Additionally, the possible annihilation or decay of dark matter (DM) particles may leave characteristic gamma-ray spectral lines or excess radiation, making them a crucial probe for unveiling the nature of DM. 
Current systematic studies of gamma-ray point sources not only enhance our understanding of extreme behaviors in celestial objects like black holes and neutron stars but also offer observational constraints for new physics beyond the Standard Model.

Gamma-ray point sources (e.g., pulsars, AGN, gamma-ray binaries) serve as natural laboratories for studying extreme astrophysical processes. 
Pulsars and their wind nebulae reveal particle acceleration mechanisms, AGN jets trace the activity of supermassive black holes, while gamma-ray binaries demonstrate interactions between compact objects and strong shock waves during accretion.
Although the Fermi-LAT catalogs systematically classify GeV sources, from the first to the fourth source catalog~\citep{2010ApJS..188..405A,2012ApJS..199...31N,2015ApJS..218...23A,2020ApJS..247...33A} and their incremental releases~\citep{2022ApJS..260...53A,2023arXiv230712546B}, their sensitivity in the TeV range remains limited. 
This may lead to missed detections of sources with high-energy cutoffs or unresolved confusion with diffuse Galactic plane emission. 
Additionally, limited angular resolution introduces positional uncertainties for point sources near extended emissions.

The Dark Matter Particle Explorer (DAMPE)~\citep{2017APh....95....6C}, nicknamed ``Wukong,'' is China's first space-based high-energy particle observatory, whose on-orbit performance over the first ten years is summarized in \citet{2026arXiv261021168G}. 
Its primary scientific objectives include indirect detection of dark matter particles and studies of high-energy astrophysics.
With its large acceptance, superior charge resolution, and unprecedented energy resolution, DAMPE delivers precise measurements of cosmic-ray spectra~\citep{DAMPE2017e, DAMPE2019p, DAMPE2021He, DAMPE2022BC, DAMPE2023pHe, DAMPE2025B, 2026Natur.653...52D, 2026arXiv261024412Y}, while placing stringent constraints on exotic particles~\citep{DAMPE2021solar, DAMPE2022fcp, DAMPE2025XS}.
Furthermore, the detector’s exceptional energy resolution and high gamma-ray energy threshold make it uniquely sensitive to monochromatic spectral lines and sharp features in the GeV–TeV regime\citep{DAMPE2022line, Liu2022, 2023PhRvD.108f3015C}.
The DAMPE data have also been used to detect the Fermi bubbles at a significance of about $26\sigma$ and to identify a GeV excess toward the Galactic center at about $7\sigma$, with spectra and morphology consistent with those measured by Fermi-LAT~\citep{2026ApJS..284...22A}.
DAMPE offers unique advantages in energy coverage, enabling precise measurements of gamma rays and cosmic rays across a broad 2 GeV–10 TeV range. 
The detector features four optimized sub-detectors: a plastic scintillator detector (PSD), a silicon-tungsten tracker (STK), a BGO calorimeter and a neutron detector (NUD). 
This design grants DAMPE exceptional photon identification and energy resolution (e.g., achieving 1$\%$ at 100 GeV) in the GeV$-$TeV range. 
Its sub-degree spatial resolution (e.g., PSF $\sim$ 0.2$^{\circ}$ at 100 GeV) significantly enhances the separation of faint point sources from complex diffuse backgrounds, particularly valuable for Galactic Center studies and high-energy transient localization.
The wide-field survey capability further enables long-term monitoring of all-sky gamma-ray sources, providing critical data to probe extreme astrophysical phenomena and potential new physics signatures.

Compared with Fermi-LAT~\citep{2009ApJ...697.1071A}, the thick calorimeter of DAMPE provides a better energy resolution for gamma rays and a lower cosmic-ray contamination of the background.
While DAMPE's angular resolution is generally comparable to Fermi-LAT's, its BGO calorimeter achieves $<1\%$ energy resolution above the 10 GeV range. 
Furthermore, DAMPE reduces the misidentification probability of charged cosmic rays as gamma-ray photons to $\sim$ 10$^{-6}$~\citep{2018RAA....18...27X}.

\section{Instrument and Data} \label{sec:data}

\subsection{The DAMPE Detector}

The DAMPE satellite features four sophisticated sub-detectors designed for high-precision cosmic ray and gamma-ray detection with exceptional background rejection.
The PSD is composed of four orthogonally arranged layers of plastic scintillator modules and achieves $>$ 99$\%$ efficiency in vetoing charged cosmic-ray backgrounds.
It measures the cosmic-ray charge and serves as an anti-coincidence detector to reject charged particles when gamma rays are selected. 
The STK features six layers of single-sided silicon microstrip detectors interleaved with 3 $\times$ 1~mm tungsten plates. 
It reconstructs particle trajectories to determine the incident direction and converts photons into electron-positron pairs. 
The BGO calorimeter includes 14 layers with 32 radiation lengths, providing unprecedented energy resolution. 
It precisely measures the energy of these particles and discriminates between hadronic and electromagnetic showers.
The NUD consists of four boron-loaded plastic scintillator blocks, and provides additional separation between electrons and hadrons.
Through synergistic operation of these subsystems, DAMPE achieves unparalleled background suppression and high-resolution gamma-ray detection across the full energy range (2 GeV–10 TeV).
On-orbit calibration~\citep{2019APh...106...18A, 2020RAA....20..153H} and alignments among sub-detectors~\citep{2018NIMPA.893...43T, 2019RAA....19...47D, 2019RAA....19...82M, 2023NIMPA104667670C} have been completed.

\subsection{Data Selection and Preprocessing}

The DAMPE dataset comprises continuous observations from January 2016 to January 2026, a span of ten years, corresponding to an effective exposure of 2803 days (7.7 years) after excluding the periods affected by the South Atlantic Anomaly (SAA) and by solar flares; the resulting live fraction is 77\%. 
Identifying gamma-rays with high efficiency while minimizing contamination from charged cosmic rays presents significant challenges.
This is achieved through the BGO calorimeter's excellent electromagnetic/hadronic shower discrimination capability and the PSD's effective veto detection of charged particles.
The event reconstruction and photon selection methodology follows the procedures detailed in~\citealt{2018RAA....18...27X}. 
The gamma-ray event selection in this analysis employs stringent criteria: we consider events within an energy range of 2 GeV to 814 GeV and require a zenith angle below 60$^{\circ}$. 

\subsection{Performance of DAMPE Gamma-Ray Observation}

DAMPE's gamma-ray data exhibit three key performances that enable unprecedented high-energy astrophysical studies. 
The effective area is about 1,200~cm$^2$ at 10~GeV and 100~GeV for normal incident events, and it is a function of energy and incident angle. 
The angular resolution is about 0.4$^{\circ}$ at 10~GeV and 0.2$^{\circ}$ at 100~GeV, and it is parameterized as point-spread function (PSF) of the angular deviation between reconstructed and primary direction. 
The energy resolution is about 1.7$\%$ at 10~GeV and 1$\%$ at 100~GeV, and it is parameterized as energy dispersion function (EDF) of the relative difference between the reconstructed and primary energy of events. 
The detailed instrument response functions (IRFs) and the analysis tools for DAMPE's gamma-ray data are introduced in \citealt{2019RAA....19..132D}. 
The boresight alignment between the DAMPE payload and satellite system is measured and corrected with several bright point-like sources~\citep{2020RAA....20...92J}.
The time variation in the effective area is derived as data-based correction factors that are applied to both the effective areas and the exposure maps~\citep{2024ApJ...976...53S}.
The PSF has been calibrated with data from regions near pulsars and bright AGNs and resulted in an improved angular resolution that closely matches our observational data~\citep{2025APh...16503058D}.

\section{Methodology} \label{sec:method}

The observed gamma-ray sky emission comprises three principal constituents: spatially structured Galactic diffuse radiation originating from cosmic ray interactions with interstellar gas and radiation fields, an isotropic diffuse background dominated by unresolved extragalactic sources and residual cosmic ray contamination, and discrete point sources representing individual astrophysical emitters.
To distinguish these components and extract high-efficiency source detections, we developed a modeling framework in which the background models and the source components are fitted simultaneously for their positional and spectral parameters, with instrument-specific responses.  

The Galactic diffuse component is modeled with a rescaled version of the Fermi-LAT interstellar emission model, the publicly available gll\_iem\_uw1216\_v13 template, which represents a smooth spatial and spectral rescaling of the widely adopted Galactic diffuse template gll\_iem\_v07~\citep{2016ApJS..223...26A}. 
This model incorporates 14 years of Fermi-LAT observations and has been specifically optimized for compatibility with the 4FGL-DR4 catalog~\citep{2023arXiv230712546B}. 
The isotropic component, comprising extragalactic gamma-ray background (EGB) and residual cosmic-ray contamination surviving the particle identification cuts, is parameterized as a spatially uniform power-law spectrum with index $\Gamma_{\rm iso}$. 
The relative contributions of these subcomponents are determined through maximum likelihood analysis at high Galactic latitude, $|b|>30^{\circ}$.

To address spatial scale dependencies in the background modeling,
we employ a multi-resolution Healpix pixelization scheme~\citep{2005ApJ...622..759G}: 
full-sky data are binned with order 9 (corresponding to 0.11$^{\circ}$ spatial resolution) to preserve fine spatial structures, while region-of-interest (ROI) analyses adopt coarser order 5 binning ($\sim$ 1.83$^{\circ}$ spatial resolution) for data fitting. 
To address the edge effects and ensure smooth transitions between ROIs, we implement a sliding window approach with 5×5 overlapping ROI grids covering 9.2$^{\circ}$ $\times$ 9.2$^{\circ}$ regions.

\subsection{Significance Map and seeds of point source candidates}

\begin{figure}[htbp]
    \centering
    \includegraphics[width=0.8\textwidth]{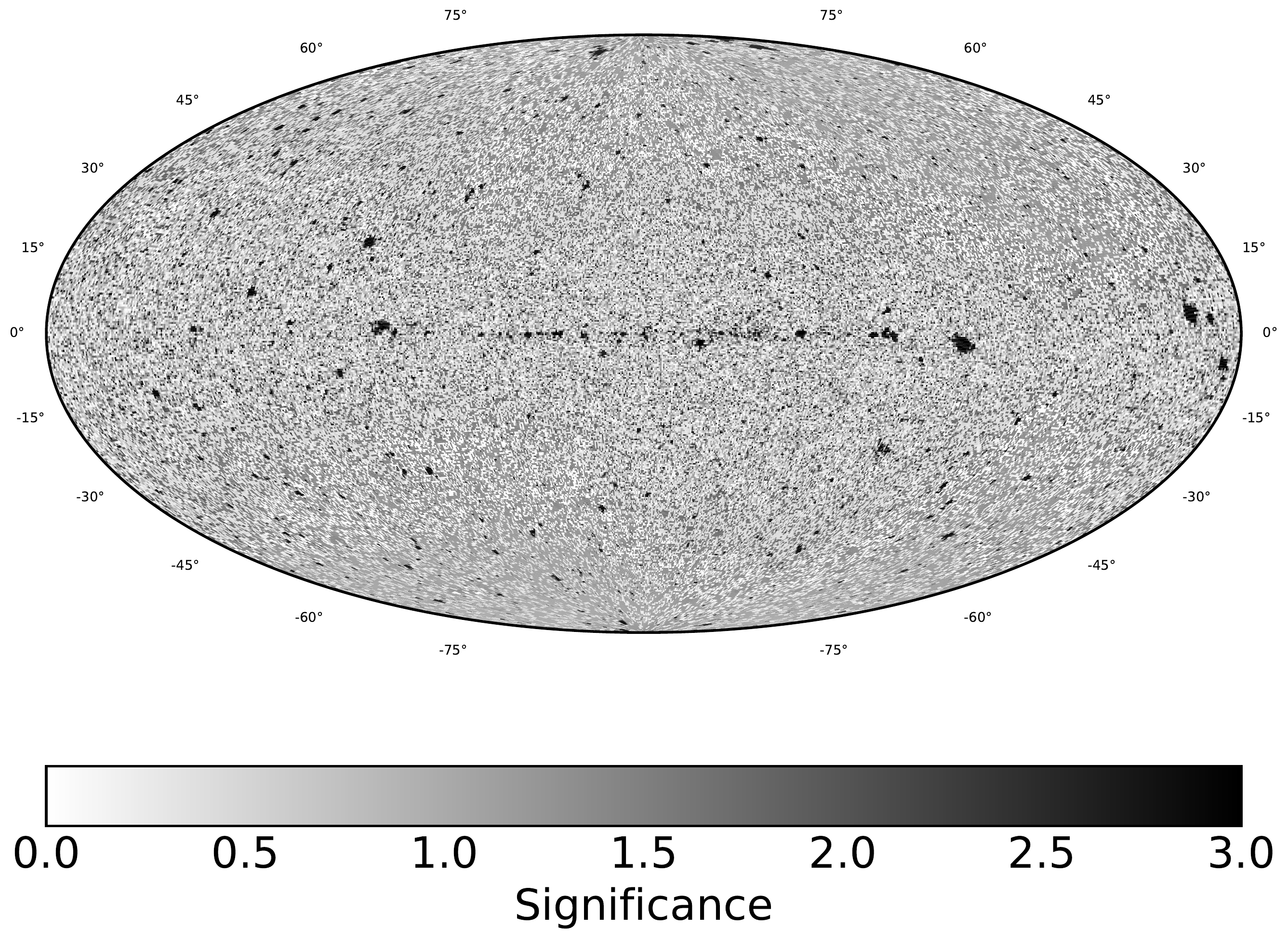}
    \caption{The full-sky significance map generated using the Li-Ma method (threshold $S > 3$).}
    \label{fig:significance}
\end{figure}

The detection of gamma-ray point sources requires careful characterization of local excesses against the complex astrophysical background. 
While the Li-Ma method~\citep{1983ApJ...272..317L} has been widely adopted in very-high-energy (VHE) gamma-ray astronomy, we have adapted the significance calculation to the properties of high-energy data.
The significance map is generated through a multi-step process:
To estimate the isotropic background in regions without point sources, we use the Li-Ma method at high Galactic latitude, $|b|>30^{\circ}$, to calculate the significance of each bin.
The significance of a pixel is defined as
$$S = \sqrt{-2 \ln \lambda} = \sqrt{2} \left\{N_{\rm on} \ln \left[ \frac{1+\alpha}{\alpha} \left( \frac{N_{\rm on}}{N_{\rm on} + N_{\rm off}} \right) + N_{\rm off} \ln \left[ (1+\alpha) \frac{N_{\rm off}}{N_{\rm on} + N_{\rm off}} \right] \right] \right\}, $$
where $N_{\rm on}$ and $N_{\rm off}$ are the number of photons in the center pixel (on region) and 24 (= 5 $\times$ 5 - 1) ROI pixels around the central ROI pixel (off region), respectively. $\alpha$ is the ratio of the exposure between on and off regions. 
To estimate the background we first mask the pixels that contain a potential source, defined as $S > 2$, and use the remaining high-latitude sky as the off-source region. 
The Galactic diffuse emission model is then used as the background template and the significance is recomputed over the whole sky.
Applying a threshold of $S > 3$ to the recomputed map leaves a final set of 2881 candidate peaks.
Figure~\ref{fig:significance} presents the full-sky significance map generated using the Li-Ma method, illustrating the spatial distribution of gamma-ray excesses relative to the diffuse background model.

\subsection{Point Source Detection Algorithm}

The procedure begins with a candidate selection phase, where each potential source is modeled as an individual power-law emitter within its local 3 $\times$ 3 ROI grid.
The likelihood model incorporates three main components: the candidate point source with PowerLaw spectrum and spectral index $\Gamma_{\rm ps}$, Galactic diffuse emission rescaled with spectral index $\Gamma_{\rm gal}$, and isotropic background with PowerLaw spectrum and spectral index $\Gamma_{\rm iso}$.
All three are described by the same power-law form, in which the free parameters are the photon index $\Gamma$ and the integral photon flux $F$ over $E_{\min}$ and $E_{\max}$,
\begin{equation}
\frac{dN}{dE} = \frac{F\,(\Gamma+1)\,E^{\Gamma}}{E_{\max}^{\Gamma+1} - E_{\min}^{\Gamma+1}},
\label{eq:powerlaw}
\end{equation}
with $\Gamma$ standing for $\Gamma_{\rm ps}$, $\Gamma_{\rm gal}$ or $\Gamma_{\rm iso}$ according to the component.
The flux $F$ is by construction the flux integrated over that band for any value of $\Gamma$, which differs from the more familiar $E^{-\Gamma}$ normalization at a fixed energy in that it keeps the integrated flux and the index nearly orthogonal in the fit. Throughout this paper the fluxes that we quote are integrated between $2$\,GeV and $814$\,GeV from the best-fit spectrum of each source.
For the catalog tables we quote instead the equivalent $E^{-\Gamma}$ parameterization normalized at the pivot energy $E_0$ of each source,
\begin{equation}
\frac{dN}{dE} = N_0 \left(\frac{E}{E_0}\right)^{-\Gamma},
\label{eq:pivotnorm}
\end{equation}
where $E_0$ is the energy at which the uncertainties of $N_0$ and $\Gamma$ are uncorrelated.
It is not a free convention: it is the pivot energy used in the Fermi-LAT catalogs, defined as the energy at which the relative uncertainty of the normalization is minimal and computed from the covariance matrix in the parabolic approximation~\citep{2012ApJS..199...31N, 2020ApJS..247...33A}, and we evaluate it for each source from its own power-law fit as
\begin{equation}
\ln E_0 = \frac{\ln E_{\rm min} - \epsilon \ln E_{\rm max}}{1-\epsilon} + \frac{1}{\Gamma-1} + \frac{{\rm cov}(I,\Gamma)}{I\,\sigma_\Gamma^2},
\qquad \epsilon \equiv \left(\frac{E_{\rm max}}{E_{\rm min}}\right)^{1-\Gamma},
\label{eq:pivot}
\end{equation}
with $E_{\rm min}$ and $E_{\rm max}$ the limits of the fitted band, $I$ and $\Gamma$ the integral flux and the photon index of that fit, and $\sigma_\Gamma^2$ the variance of $\Gamma$; the energies are expressed in GeV. Because the two parameterizations describe the same function, $\Gamma$, TS and the integral flux are identical in both, and only the reference energy of the normalization changes: $E_0$ ranges from $2.4$ to $34$\,GeV with a median of $5.8$\,GeV, so every pivot lies inside the analyzed band. At the pivot the correlation between $N_0$ and $\Gamma$ is below $10^{-3}$ for the median source. The same convention is used for the curved spectra of Section~\ref{sec:curvature}, so every entry of the catalog is described by a normalization, a pivot energy and one or two shape parameters, without a fixed reference energy common to all sources.
We define the test statistic (TS) value, following \citet{1996ApJ...461..396M}, as 
$${\rm TS} = -2 \ln \frac{L_{\rm bkg+ps}}{L_{\rm bkg}},$$
where $L_{\rm bkg+ps}$ and $L_{\rm bkg}$ are the likelihood values of models with and without point source, respectively. 
We impose a preliminary detection threshold of TS $>$ 16 (corresponding to a local significance of $\sim$ 3.6$\sigma$ for 2 degrees of freedom), identifying 488 candidates over the full sky.

To address source confusion in crowded regions and mitigate over-subtraction artifacts, the second phase expands the model to encompass all sources within a 5×5 ROI grid ($\sim$ 9.2$^{\circ}$ $\times$ 9.2$^{\circ}$), enabling simultaneous optimization of spectral parameters for neighboring sources.
Spatial cross-matching with a 0.2$^{\circ}$ tolerance radius removes duplicates arising from PSF broadening, refining the list to 436 candidates.

The subsequent positional refinement stage introduces two position parameters ($l$, $b$), employing a simplex minimization algorithm to optimize source coordinates. 
The final validation stage executes a global fit across all ROIs, incorporating full spectral-spatial parameter freedom.
When all sources inside an ROI fall below the threshold, the brightest one is provisionally retained by a fallback rule in order not to leave the ROI empty; each such source is then re-fitted alone after removing the other sources of its ROI, and only those that remain significant are kept.
We enforce a threshold of TS $>$ 25 (equivalent to $\sim$ 4$\sigma$ for 4 degrees of freedom), culminating in a blind catalog of 369 sources.

\subsection{Source Detection with 4FGL-DR4 Seeds and the Final Union Sample} \label{sec:seed}

As a cross-check of the blind search and to improve the completeness of the sample, we performed a second detection pass in which the published positions of known Fermi-LAT sources served as seeds.
Starting from the 4FGL-DR4 catalog~\citep{2023arXiv230712546B}, every source that falls inside the analyzed region is inserted into the model at its cataloged position and its spectrum is described by the same power-law parameterization adopted in the blind search.
The event selection, instrument response functions, Galactic diffuse template and isotropic background are identical to those of the blind analysis (Section~\ref{sec:method}), and each seed is processed through the same hierarchical fitting sequence, including the fallback rule for regions of interest that would otherwise be left empty.
Of the 7195 4FGL-DR4 sources used as seeds, 654 survive the single-source power-law fit, 504 the multi-source ROI fit, and 413 the simultaneous positional and spectral fit with the final threshold of TS $>$ 25, so the seeded pass retains a smaller fraction of its seeds than the blind pass (5.7\% against 12.8\%), as expected since the seeds are a flux-limited catalog rather than a set of local significance peaks.
Table~\ref{tab:pipeline} collects these numbers together with the corresponding ones for the blind search.

\begin{table}[!h]
    \centering
    \begin{tabular}{|l|c|c|c|c|}
     \hline
        Sample & seeds & PL fit (TS $>$ 16) & ROI fit (TS $>$ 16) & ROI positional and spectral fit (TS $>$ 25)\\
     \hline
     Blind search        & 2881 & 488 & 436 & 369\\
     \hline
     4FGL-DR4 seeded     & 7195 & 654 & 504 & 413\\
     \hline
    \end{tabular}
    \caption{Candidates retained at each stage of the two pipelines, before the removal of the two sources that are not independent objects (Section~\ref{sec:seed}). The blind search starts from the 2881 significance peaks of Section~\ref{sec:method} and the seeded search from the 7195 4FGL-DR4 sources of the analyzed region.}
    \label{tab:pipeline}
\end{table}

The blind and seeded samples are then cross-matched with a tolerance radius of 0.5$^{\circ}$, which leaves 361 sources in common, 8 detected only in the blind search and 52 only in the seeded analysis, so that their union is exactly the 421 sources of the final catalog.
Because the two searches are affected by different systematics, the blind search being driven by the local significance of the data and the seeded search exploiting a priori positions, their union provides a more complete census of the DAMPE sky.
The 361 sources in common are described by the position-optimized blind solutions, while the 52 seeded-only sources are described by their seeded fits.
In the final catalog all sources are designated \texttt{DAMPE JHHMM.M$\pm$DDMM} according to their fitted J2000 coordinates, following the convention adopted for the Fermi-LAT catalogs (for the seeded-only sources the designation is derived from their seeded positions).

\section{The Gamma-ray Source Catalog} \label{sec:catalog}

\subsection{Classification and Distribution of the sources}

The blind search yields 369 sources and the 4FGL-DR4-seeded analysis 413, of which 361 are common to both samples, leaving 8 candidates that only the blind search finds and 52 that only the seed finds.
Two pairs of these candidates are the same object seen twice, once as a point source and once inside an extended template: the seeded fit of DAMPE J0616.5$+$2241 lies inside the point-spread function of IC~443, and the blind detection of DAMPE J1856.5$+$0121 is the point-source representation of W44, which the seeded analysis also recovers; in both cases the extended counterpart is kept and the duplicate is merged with it (Section~\ref{sec:extsrc}).
The final catalog therefore contains 421 sources: 369 from the blind sample, of which 361 are also recovered by the seeded analysis, plus 52 that only the seed finds.

\begin{figure}[htbp]
    \centering
    \includegraphics[width=0.52\textwidth]{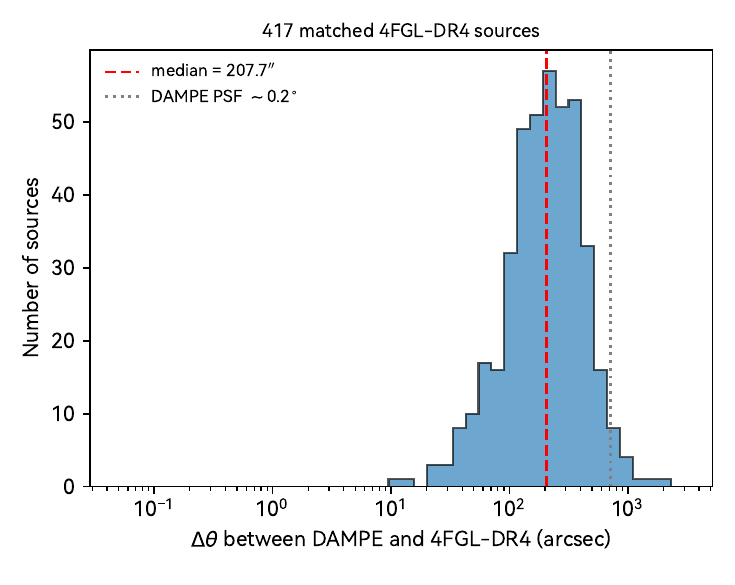}
    \caption{Positional accuracy of the catalog: separation between the DAMPE catalog positions and those of the 417 matched 4FGL-DR4 sources. The dashed line marks the median and the dotted line the typical DAMPE point-spread function at 100\,GeV. Both axes are logarithmic and expressed in arcsec.}
    \label{fig:catalog_offset}
\end{figure}

The positional accuracy of the catalog is quantified in Figure~\ref{fig:catalog_offset}.
Panel (a) compares the positions obtained by the two searches for the 361 sources that they have in common, so the blind and the seeded analyses converge on the same solution and the cataloged position does not depend on how a source was found.
Panel (b) compares the DAMPE positions with those of the 417 matched 4FGL-DR4 sources, and the offsets are consistent with the instrumental point-spread function.
This confirms both the reliability of the positional fit and the astrometric alignment of the DAMPE data.

The 421 sources of the final catalog are classified by their most probable counterpart, following the associations of the 4FGL-DR4 catalog and, where no 4FGL-DR4 association exists, by an explicit search in the literature.
The result is given in Table~\ref{tab:srcType}.

\begin{table}[!h]
    \centering
    \begin{tabular}{|c|c|}
        \hline
        source type & number \\
        \hline
        AGN & 312 \\
        Pulsar & 70 \\
        SNR/PWN & 16 \\
        Binary & 6 \\
        Globular Cluster & 2 \\
        Galactic Center & 1 \\
        Fermi Unassociated & 11 \\
        Unassociated & 3 \\
        \hline
        Total & 421 \\
        \hline
    \end{tabular}
    \caption{Classification of the 421 gamma-ray sources in the final union catalog by source type.}
    \label{tab:srcType}
\end{table}

\begin{figure}[htbp]
    \centering
    \includegraphics[width=0.95\textwidth]{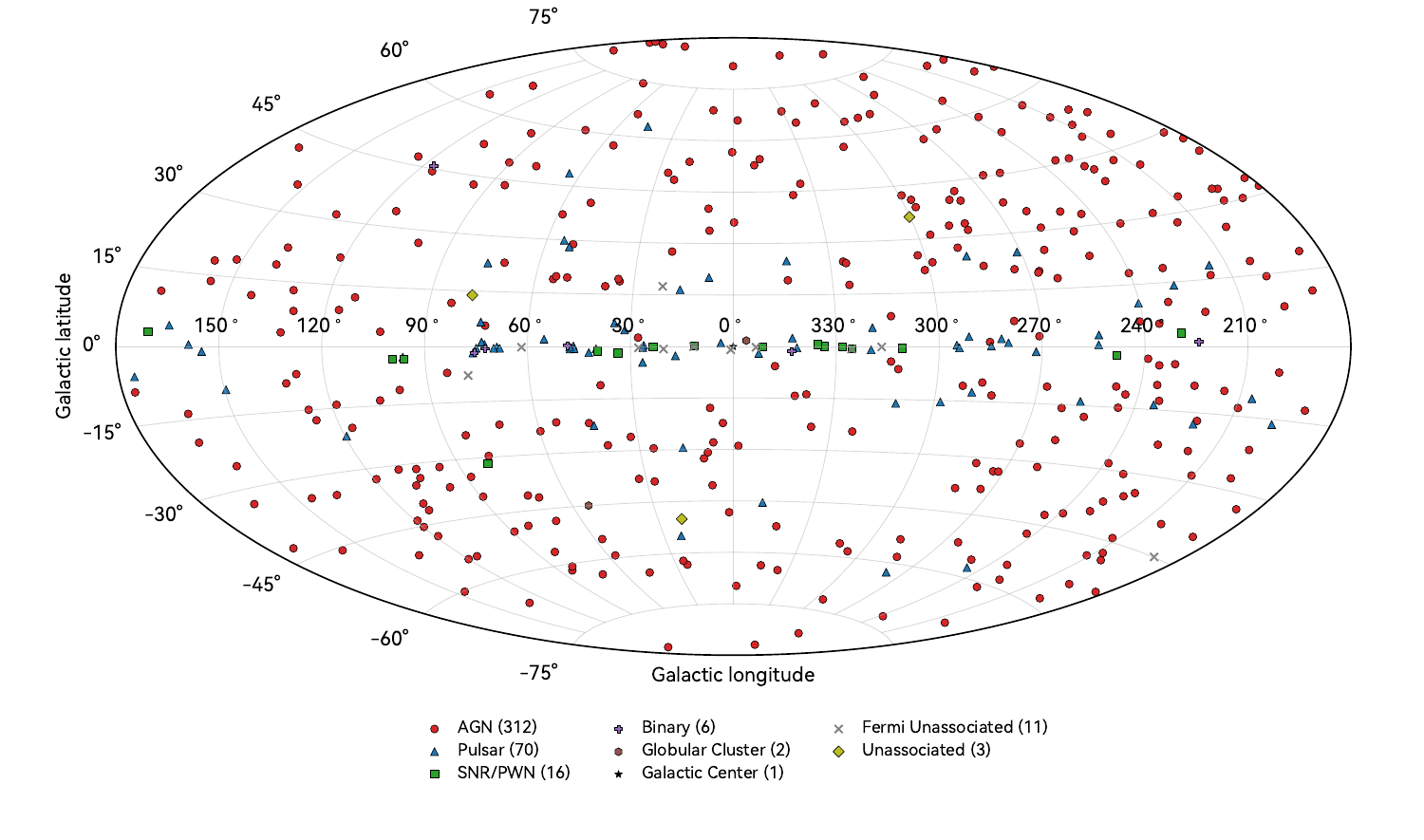}
    \caption{Full-sky distribution of the 421 DAMPE sources in Galactic coordinates. Both the color and the marker encode the source class, and the eight classes of Table~\ref{tab:srcType} are shown separately in the legend below the map, where ``Fermi Unassociated'' denotes sources without an identified counterpart in 4FGL-DR4 and ``Unassociated'' those without any known counterpart. AGN dominate the high-latitude sky, whereas pulsars and the other Galactic classes trace the Galactic plane.}
    \label{fig:catalog_skymap}
\end{figure}

Figure~\ref{fig:catalog_skymap} shows their full-sky distribution in Galactic coordinates, color-coded by source type.
The sources concentrate strongly toward the Galactic plane: 103 sources (24\%) lie at $|b|<10^{\circ}$, 221 (52\%) at $|b|<30^{\circ}$, while the remaining 200 (48\%) are found at high Galactic latitudes ($|b|>30^{\circ}$).
As expected for a GeV--TeV all-sky catalog, active galactic nuclei (AGN) dominate the high-latitude population, whereas pulsars and the other Galactic source classes are concentrated along the plane.

\begin{figure}[htbp]
    \centering
    \includegraphics[width=0.9\textwidth]{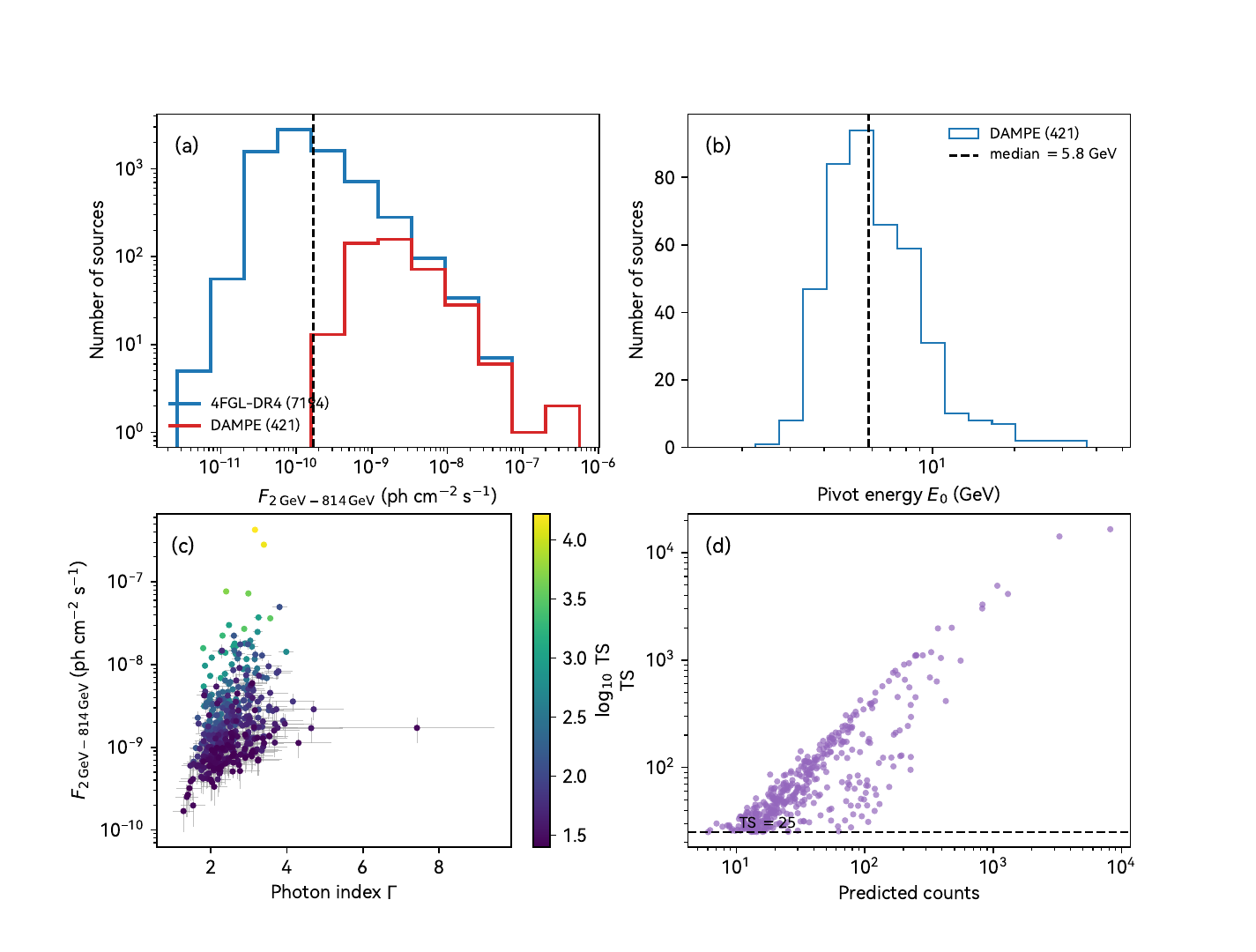}
    \caption{Statistical properties of the 421-source catalog. (a) Number of sources in each of twelve logarithmic bins of integral flux for the DAMPE catalog (red) and for the full 4FGL-DR4 catalog (blue) between 2\,GeV and 814\,GeV; the dashed line marks the flux of the faintest DAMPE source, i.e. the threshold of the catalog, $1.69\times10^{-10}$\,ph\,cm$^{-2}$\,s$^{-1}$. (b) Distribution of the pivot energy $E_0$ of the catalog fits, with the median of the catalog marked by the dashed line. (c) Integral photon flux against photon index, coloured by $\log_{10}$~TS; the error bars are the $1\sigma$ uncertainties of the two quantities, the flux error including the contribution of the index uncertainty through the covariance of the fit. (d) Test statistic against the predicted number of counts, with the threshold marked.}
    \label{fig:catalog_stats}
\end{figure}

The distribution of the source properties is summarized in Figure~\ref{fig:catalog_stats}.
Panel (a) compares the number of sources per flux bin with the same histogram for the full 4FGL-DR4 catalog: the two distributions agree above $5\times10^{-9}$~ph~cm$^{-2}$~s$^{-1}$, where both catalogs contain essentially the same objects, and below that flux the DAMPE counts fall away faster than the Fermi ones, the cumulative numbers being 70 against 93 at $5\times10^{-9}$ and 298 against 512 at $10^{-9}$~ph~cm$^{-2}$~s$^{-1}$.
The 4FGL-DR4 histogram extends about a decade below the faintest DAMPE source, which marks the threshold of the catalog, so the drop of the DAMPE counts at the faint end measures the sensitivity gap between the instruments rather than a difference between the catalogs.
Panel (b) shows the distribution of the pivot energy, which reflects where each spectrum is best constrained: it peaks near $4$--$7$\,GeV, with a median of $5.8$\,GeV, and the few sources above $20$\,GeV are those whose signal is dominated by the highest energies of the band.
Panel (c) shows the flux--index plane (median flux $1.6\times10^{-9}$~ph~cm$^{-2}$~s$^{-1}$) with the significance encoded in the color, and panel (d) the test statistic against the number of predicted counts, which confirms that the threshold is defined by TS and cuts across the counts distribution rather than following it.

\begin{figure}[htbp]
    \centering
    \includegraphics[width=0.98\textwidth]{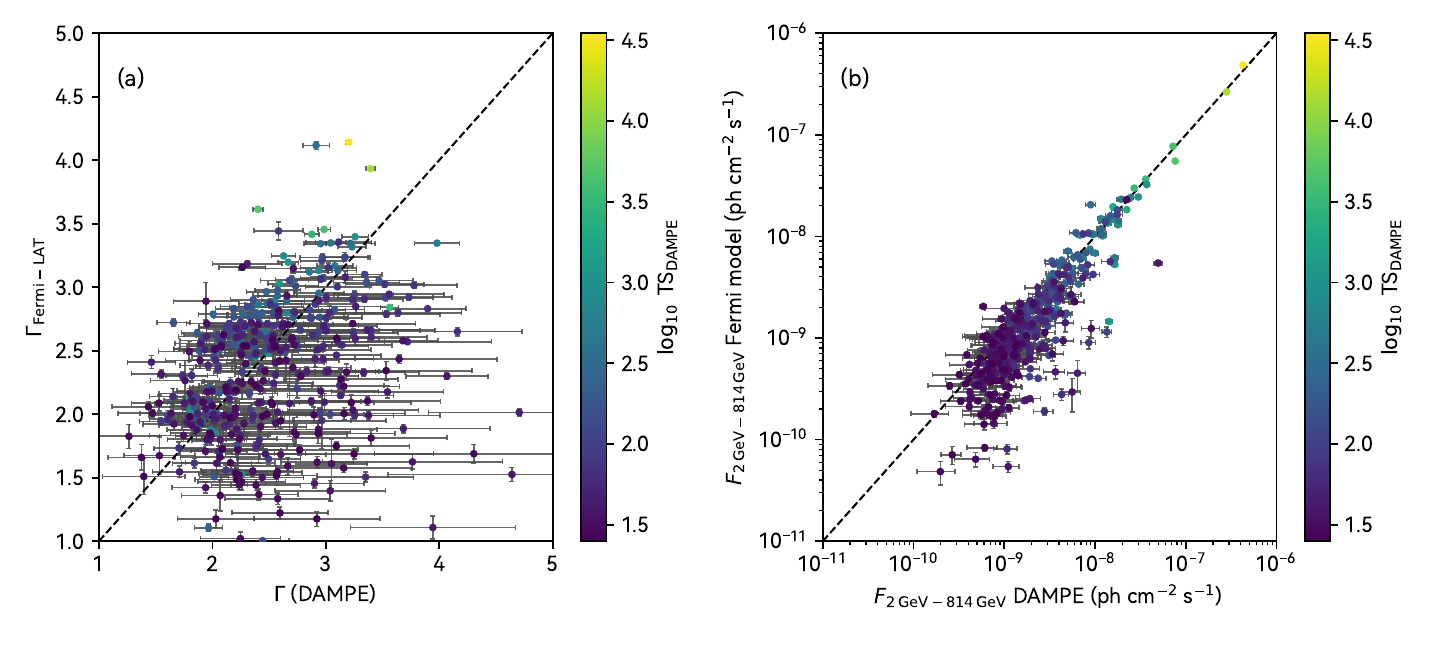}
    \caption{Comparison of the DAMPE catalog with the Fermi-LAT 4FGL-DR4 measurements for the 417 matched sources: (a) photon index, obtained from the published Fermi SEDs after removing the upper limits, and (b) integral photon flux between 2\,GeV and 814\,GeV, computed from the best-fit 4FGL-DR4 spectral models. The dashed line is the 1:1 relation and the color encodes $\log_{10}$~TS$_{\rm DAMPE}$; the error bars are the $1\sigma$ uncertainties, and for the Fermi index the uncertainty of the corresponding index parameter of the 4FGL-DR4 fit is used, while the relative uncertainty of the 1--100\,GeV flux is propagated to the 2\,GeV--814\,GeV band for the Fermi flux. In panel~(a) both indices are power laws fitted over the respective band.}
    \label{fig:fermi_compare}
\end{figure}

Finally, Figure~\ref{fig:fermi_compare} compares the DAMPE measurements with the Fermi-LAT 4FGL-DR4 spectral energy distributions (SEDs) in the same nominal band.
For each matched source we extract the published SED points and fit a power law over the band after discarding the high-energy upper limits, which are identified as SED points lying above the model confidence band.
The band indices agree well, with medians of $\Gamma_{\rm DAMPE}=2.42$ and $\Gamma_{\rm Fermi}=2.39$; the largest deviations occur for the pulsars whose Fermi spectra are strongly curved, for which a single power law fitted over the whole band cannot reproduce the cutoff shape.

\subsection{Phase-folded confirmation of the pulsars} \label{sec:phase}

A pulsar identification can be verified by folding the arrival times with a published ephemeris.
For every catalog position we selected the photons within $2^{\circ}$ with $E\ge2$\,GeV, weighted each of them with the DAMPE point-spread function, and computed the phase with the PINT software~\citep{2021ApJ...911...45L} using the ephemeris published in the third Fermi-LAT catalog of gamma-ray pulsars~\citep{2023ApJ...958..191S}, hereafter 3PC.
The pulsed fraction is then measured with the weighted H-test of \citet{1989A&A...221..180D}, $H=\max_{m\le20}\left[(2/\Sigma w^2)\sum_{k\le m}|\sum_j w_j e^{2\pi ik\phi_j}|^2-4(m-1)\right]$, using the photon weights of \citet{2011ApJ...732...38K}, and the cumulative significance $\sigma(t)$ is obtained by applying the same statistic to all photons up to year $t$ and inverting the H-test distribution~\citep{2010A&A...517L...9D}.
The maximum of $\sigma(t)$ within the interval covered by the ephemeris is the highest confidence with which the source can be claimed at any epoch, and the cumulative curve and the phaseogram are both restricted to that interval, so that no phase is extrapolated beyond the validity of the timing model.

\begin{figure}[htbp]
    \centering
    \includegraphics[width=\textwidth]{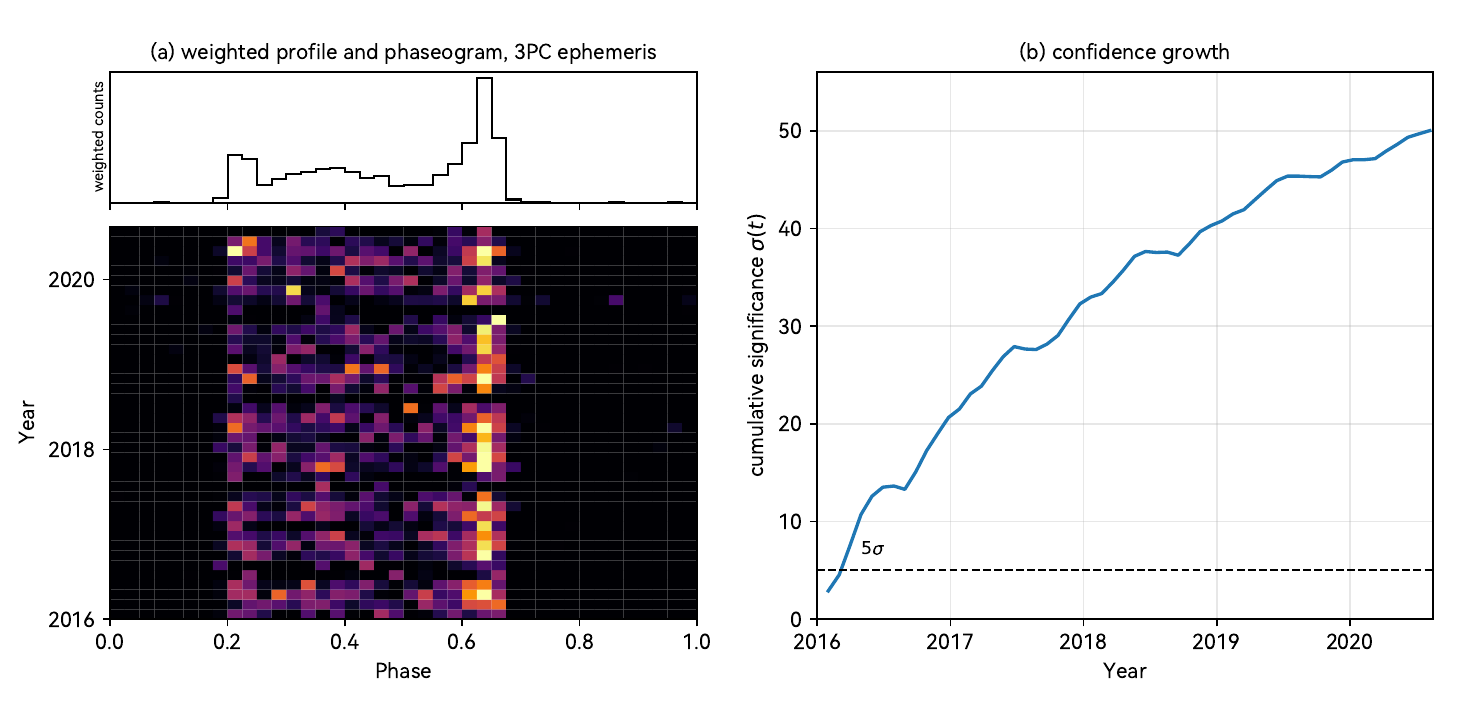}
    \caption{Phase-folded test for the Vela pulsar (DAMPE J0835.5$-$4510). (a) Weighted pulse profile (top) and phaseogram (bottom) of the 4288 photons within $2^{\circ}$ of the catalog position detected between 2016 January and the end of the ephemeris with $E\ge2$\,GeV, weighted with the DAMPE point-spread function, with the phase computed from the 3PC ephemeris; in the phaseogram the colour scale gives the summed weight in each phase--year cell and the pulsed emission appears as a vertical band. (b) Cumulative significance of the weighted H-test as a function of epoch, computed from the same photons; the dashed line marks $5\sigma$, the significance rises to $50.0\sigma$ in 2020/08, which is the end of the interval covered by the ephemeris.}
    \label{fig:phase_vela}
\end{figure}

Seventeen positions reach a peak significance of $5\sigma$ or more, and they are listed in Table~\ref{tab:phasefold} with the corresponding catalog entries.
The two brightest sources of the catalog dominate the sample: Vela reaches $\sigma_{\rm peak}=50.0$ and Geminga $41.4$.
The remaining fifteen peaks lie between $5.0\sigma$ and $15.3\sigma$, with a median of $6.9\sigma$.
Figure~\ref{fig:phase_vela} shows the test for Vela: in panel~(a) the phaseogram over the interval covered by the ephemeris, in which the pulsed emission appears as a vertical band of dark cells, and in panel~(b) the cumulative significance, which rises to its maximum and then declines as the extrapolated ephemeris loses coherence.
The phaseograms of the other sixteen pulsars are collected in Figure~\ref{fig:phase_grid} of Appendix~\ref{app:phase}.

\begin{deluxetable*}{l l r r r r c}
\tablecaption{Phase-folded confirmation of the seventeen pulsars whose weighted H-test reaches a peak significance of $5\sigma$ or more within the interval covered by their ephemeris. $N$, $\Sigma w$ and $H_{\rm peak}$ are the number of photons within $2^{\circ}$ of the catalog position with $E\ge2$\,GeV, their total weight, and the value of the weighted H-test, $H=\max_{m\le20}\left[(2/\Sigma w^2)\sum_{k\le m}|\sum_j w_j e^{2\pi ik\phi_j}|^2-4(m-1)\right]$, all at the epoch at which the cumulative significance $\sigma_{\rm peak}$ is largest, so that the three quantities refer to the same sample. The photons are those detected between 2016 January and the end of the ephemeris of the pulsar, which is given in the last column as year/month and is the interval shown in Figures~\ref{fig:phase_vela} and~\ref{fig:phase_grid}. Photons are weighted with the DAMPE point-spread function and phases are computed with the 3PC ephemeris of \citet{2023ApJ...958..191S} (Section~\ref{sec:phase}).\label{tab:phasefold}}
\tablehead{\colhead{DAMPE} & \colhead{PSR} & \colhead{$N$} & \colhead{$\Sigma w$} & \colhead{$H_{\rm peak}$} & \colhead{$\sigma_{\rm peak}$} & \colhead{End of ephemeris}}
\startdata
J0835.5-4510 & \texttt{PSR J0835-4510} & 4287 & 783.4 & 2628.7 & \textbf{50.0} & 2020/08 \\
J0633.9+1746 & \texttt{PSR J0633+1746} & 2646 & 517.3 & 1827.1 & \textbf{41.4} & 2022/11 \\
J1709.8-4430 & \texttt{PSR J1709-4429} & 877 & 110.7 & 284.6 & \textbf{15.3} & 2019/07 \\
J2021.0+3651 & \texttt{PSR J2021+3651} & 504 & 32.6 & 177.4 & \textbf{11.8} & 2019/07 \\
J0007.0+7303 & \texttt{PSR J0007+7303} & 249 & 36.4 & 100.5 & \textbf{8.7} & 2018/01 \\
J2229.3+6112 & \texttt{PSR J2229+6114} & 351 & 17.8 & 92.9 & \textbf{8.4} & 2019/11 \\
J1809.8-2332 & \texttt{PSR J1809-2332} & 586 & 29.9 & 87.5 & \textbf{8.1} & 2019/06 \\
J1028.4-5816 & \texttt{PSR J1028-5819} & 729 & 22.1 & 86.5 & \textbf{8.1} & 2019/05 \\
J2032.4+4126 & \texttt{PSR J2032+4127} & 768 & 17.9 & 64.5 & \textbf{6.9} & 2019/06 \\
J0534.6+2200 & \texttt{PSR J0534+2200} & 243 & 47.8 & 61.5 & \textbf{6.7} & 2018/01 \\
J1953.5+3248 & \texttt{PSR J1952+3252} & 89 & 5.5 & 43.4 & \textbf{5.5} & 2018/01 \\
J1907.9+0601 & \texttt{PSR J1907+0602} & 469 & 15.9 & 39.5 & \textbf{5.3} & 2019/01 \\
J0633.2+0635 & \texttt{PSR J0633+0632} & 133 & 3.8 & 38.9 & \textbf{5.2} & 2019/08 \\
J1058.3-5229 & \texttt{PSR J1057-5226} & 153 & 12.8 & 37.6 & \textbf{5.1} & 2019/11 \\
J1732.7-3129 & \texttt{PSR J1732-3131} & 804 & 23.8 & 37.0 & \textbf{5.1} & 2019/08 \\
J1826.1-1257 & \texttt{PSR J1826-1256} & 709 & 21.9 & 36.9 & \textbf{5.1} & 2019/04 \\
J1836.2+5924 & \texttt{PSR J1836+5925} & 372 & 57.0 & 35.9 & \textbf{5.0} & 2019/08 \\
\enddata
\end{deluxetable*}

\subsection{Curvature in the Source Spectra} \label{sec:curvature}

\begin{figure}[htbp]
    \centering
    \includegraphics[width=\textwidth]{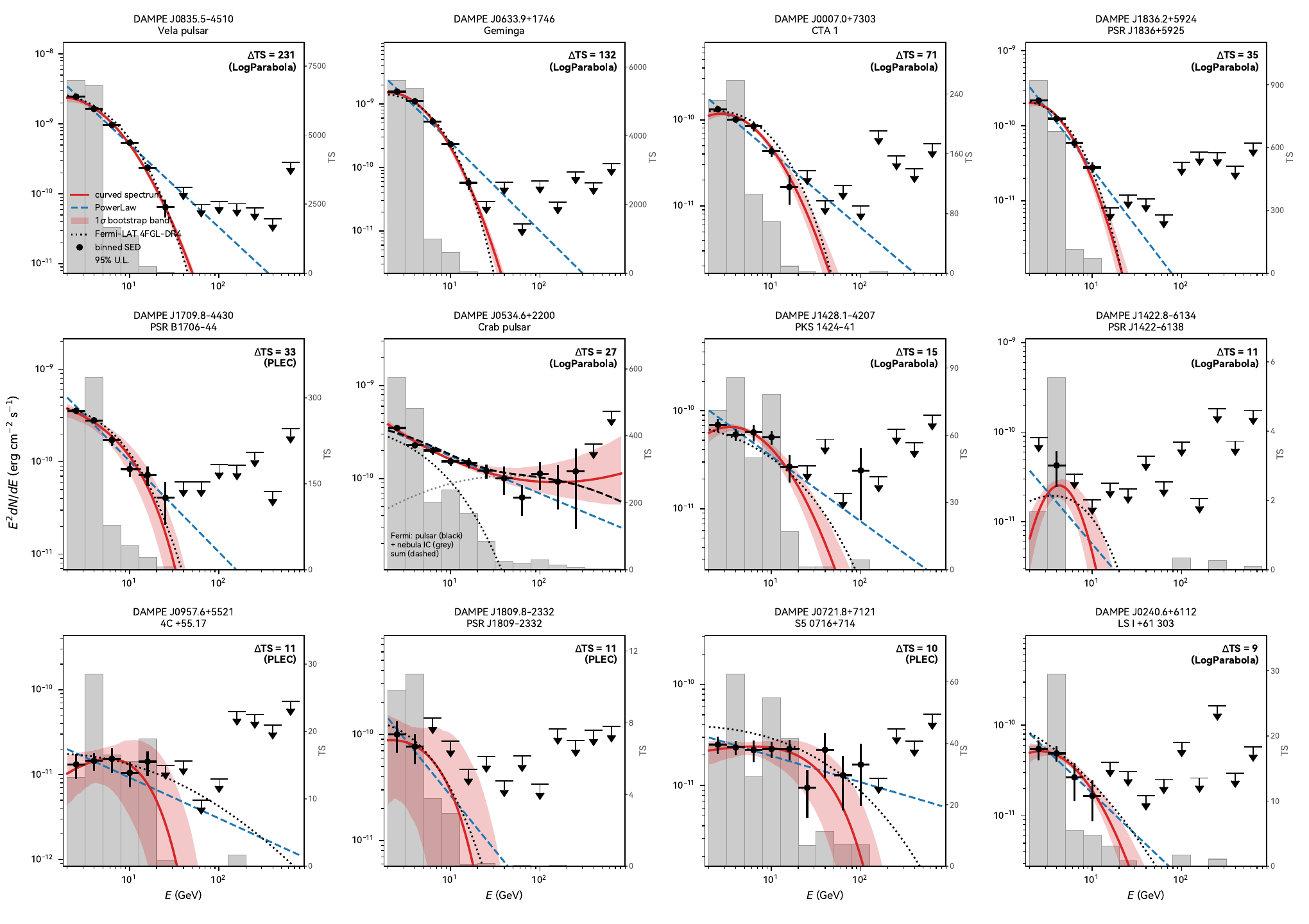}
    \caption{Spectral energy distributions of the twelve sources with a significant curvature ($\Delta$TS $>9$), ordered as in Table~\ref{tab:curved}; each panel gives the DAMPE name together with the identified counterpart. The black points are the fluxes measured in independent energy bins (5 bins per decade, with the bin width shown as a horizontal bar) and the arrows are one-sided 95\% confidence upper limits ($\Delta(-2\ln L)=2.71$), which are also computed for the bins with no detected event. The red curve is the curved spectral shape with the larger $\Delta$TS, which is also the template used to measure the bin fluxes, and the blue dashed curve is the pure power law, the red band is the $1\sigma$ uncertainty of that shape obtained by drawing its normalisation and shape parameters from the values and uncertainties tabulated in Tables~\ref{tab:cataloglp} and~\ref{tab:catalogplec}, and the black dotted curve is the best-fit 4FGL-DR4 spectrum of the same source, drawn in the Crab panel as two components, the pulsar (black dotted) and the nebular inverse Compton (grey dotted), together with their sum (dashed), the nebular synchrotron component falling below them by four orders of magnitude above 2\,GeV; the upper-right corner of each panel gives the value of $\Delta$TS together with the adopted shape (LP for log-parabola, PLEC for the super-exponential cutoff). The grey histogram shows the test statistic of each bin on the right-hand axis.}
    \label{fig:curved_sed}
\end{figure}

To test whether the DAMPE data require a curved spectrum, we selected the 366 catalog sources whose 4FGL-DR4 counterpart is described by a non-power-law model (290 log-parabolas and 76 super-exponential cutoffs).
For each of them we repeated the ROI fit with the methodology of Section~\ref{sec:seed} kept unchanged, but replacing the power-law description of the target source with a curved model, either a log-parabola,
\begin{equation}
\frac{dN}{dE} \propto \left(\frac{E}{E_0}\right)^{-(\alpha + \beta \ln (E/E_0))},
\end{equation}
or a super-exponential cutoff (PLEC),
\begin{equation}
\frac{dN}{dE} \propto \left(\frac{E}{E_0}\right)^{\gamma_1} \exp\!\left[-\left(\frac{E}{E_{\rm c}}\right)^{\Gamma_2}\right],
\end{equation}
and compared the test statistic of the two fits with the power-law result.
Both curved models have three free spectral parameters (a normalization and two shape parameters), i.e. one more than the two-parameter power law $dN/dE \propto E^{-\Gamma}$.
The pivot energy $E_0$ of the curved fits is the same quantity, computed for each source from its power-law fit with Eq.~(\ref{eq:pivot}).
The last term is the covariance between the two fitted parameters, which vanishes only at the decorrelated pivot, and the residuals of Eq.~(\ref{eq:pivot}) are of order $10^{-21}$ in the covariance itself, so $E_0$ is obtained to numerical precision.
The resulting values lie between $2.4$ and $34$\,GeV, inside the analyzed band, so the shape parameters of the curved fits are close to diagonal in the fit covariance and the value of $\beta$ does not depend on the arbitrary choice of a reference energy.
The super-exponential index $\Gamma_2$ is not fitted: over 2\,GeV--814\,GeV it is poorly constrained by the present statistics, so it is held fixed and the PLEC model keeps the same three free parameters as the log-parabola.
Two values are used.
The reference value is $\Gamma_2=1$, the form adopted for the PLEC curves of Figure~\ref{fig:curved_sed} and for the values quoted in the text.
The second is the value fitted for that source in 4FGL-DR4.
Table~\ref{tab:curved} lists the improvement obtained with both settings, and the two differ by more than three units of $\Delta$TS for seven of the ten sources that have a Fermi super-exponential spectrum; the fixed value of unity is the better description for six of them, so no single choice is preferred by the data and both are reported.
The improvement $\Delta{\rm TS} = {\rm TS}_{\rm curved} - {\rm TS}_{\rm PL}$ therefore follows a $\chi^2$ distribution with one degree of freedom, and following the Fermi-LAT catalogs~\citep{2020ApJS..247...33A} a curvature is considered significant when $\Delta{\rm TS} > 4$ ($\sim 2\sigma$); we keep the stricter $\Delta{\rm TS} > 9$ ($\sim 3\sigma$) for the sources whose curved shape is adopted in the catalog.

Twelve of the 366 sources show a significant improvement for at least one of the two curved models ($\Delta{\rm TS}>9$); they are listed in the upper block of Table~\ref{tab:curved}, ordered by decreasing $\Delta$TS, and their binned spectral energy distributions are compared with the power law and with the preferred curved shape in Figure~\ref{fig:curved_sed}. A further fifteen sources lie in the marginal range $4\le\Delta{\rm TS}\le9$ and are listed in the lower block of the same table; for them the improvement reaches $\sim2\sigma$ but not $3\sigma$, so their catalog spectra are left as single power laws.
For ten of them the curvature is significant for both models, while one is significant only for the log-parabola and one only for the PLEC model.
Ten of the twelve have Fermi-LAT spectra of the super-exponential-cutoff type, including the two brightest sources of the catalog, Vela (J0835.5$-$4510, $\Delta{\rm TS}=231$) and Geminga (J0633.9$+$1746, $\Delta{\rm TS}=132$); the remaining two are log-parabola type sources.
The position of every source is left free in the curved fits.
The cutoff energy of the super-exponential model is a different matter: for five of the sources it reaches the lower limit of the fit, below the 2\,GeV threshold of the data, which means that the data only require a spectral break at or below the start of the band and constrain $E_{\rm c}$ from above rather than measuring it.
The two catalogs nevertheless agree on the shape of the cutoff in the sources where it is constrained, the DAMPE values of $E_{\rm c}$ lying between 2 and 11\,GeV for those fits that converge to an interior solution.
Two candidates of the selection, J0616.5$+$2241 and J1856.5$+$0121, are not independent objects: the first lies inside the extended template of IC~443 and the second is the point-source representation of W44, so each is merged with its extended counterpart and counted once. The tests are described in Section~\ref{sec:extsrc}.

\startlongtable
\begin{deluxetable*}{l l l r r r r}
\tablecaption{\sloppy\emergencystretch=3em Sources with a significant preference for a curved spectrum in the 2\,GeV--814\,GeV data ($\Delta$TS $>9$ for at least one of the curved models). $\Delta$TS$_{\rm LP}$ is the improvement of the log-parabola over the power law, and the two PLEC columns are those of a super-exponential cutoff whose exponential index is fixed to unity or to the value fitted for that source in 4FGL-DR4, a dash marking the two log-parabola sources for which no such index exists. The upper block lists the sources with $\Delta$TS $>9$ for at least one curved model, whose curved shape is adopted in the catalog, and the lower block the sources with $4\le\Delta$TS$\le9$, which are left as power laws; for the latter only the log-parabola and the fixed-index PLEC fits were run, so the third column is empty. The largest of the three improvements is in bold, and a dagger marks the sources that share their region of interest with an extended source (Section~\ref{sec:extsrc}).\label{tab:curved}}
\tablehead{\colhead{DAMPE} & \colhead{4FGL} & \colhead{Spectral model} & \colhead{TS$_{\rm PL}$} & \colhead{$\Delta$TS$_{\rm LP}$} & \colhead{$\Delta$TS$^{\Gamma_2=1}_{\rm PLEC}$} & \colhead{$\Delta$TS$^{\Gamma_2={\rm 4FGL}}_{\rm PLEC}$}}
\startdata
DAMPE J0835.5-4510 & J0835.3-4510 (Vela pulsar)$^\dagger$ & PLEC & 16525.7 & \textbf{231.5} & 208.5 & 183.6 \\
DAMPE J0633.9+1746 & J0633.9+1746 (Geminga) & PLEC & 14160.7 & \textbf{131.6} & 124.5 & 127.8 \\
DAMPE J0007.0+7303 & J0007.0+7303 (CTA~1) & PLEC & 3022.4 & \textbf{71.3} & 66.5 & 31.5 \\
DAMPE J1836.2+5924 & J1836.2+5925 (PSR J1836$+$5925) & PLEC & 3287.4 & \textbf{34.5} & 33.5 & 32.1 \\
DAMPE J1709.8-4430 & J1709.7-4429 (PSR B1706$-$44) & PLEC & 4130.7 & 30.9 & \textbf{32.8} & 25.9 \\
DAMPE J0534.6+2200 & J0534.5+2200 (Crab pulsar) & PLEC & 4919.9 & \textbf{26.8} & 19.6 & 19.6 \\
DAMPE J1428.1-4207 & J1427.9-4206 (PKS 1424$-$41) & PLEC & 1187.5 & \textbf{14.8} & 12.1 & 12.9 \\
DAMPE J1422.8-6134 & J1422.5-6137 (PSR J1422$-$6138) & PLEC & 50.4 & \textbf{11.4} & 10.9 & 7.7 \\
DAMPE J0957.6+5521 & J0957.6+5523 (4C $+$55.17) & LogParabola & 392.7 & 10.6 & \textbf{11.2} & --- \\
DAMPE J1809.8-2332 & J1809.8-2332 (PSR J1809$-$2332)$^\dagger$ & PLEC & 442.2 & 10.7 & \textbf{10.9} & 4.1 \\
DAMPE J0721.8+7121 & J0721.9+7120 (S5 0716$+$71) & PLEC & 1103.0 & 9.5 & \textbf{9.8} & 6.0 \\
DAMPE J0240.6+6112 & J0240.5+6113 (LS I $+$61 303)$^\dagger$ & LogParabola & 688.6 & \textbf{9.3} & 7.4 & --- \\
\hline
\hline
DAMPE J0538.9-4402 & J0538.8-4405 (PKS 0537-441) & PLEC & 195.9 & 0.9 & \textbf{8.9} & --- \\
DAMPE J0631.2-2408 & J0630.9-2406 (TXS 0628-240) & PLEC & 175.9 & 6.7 & \textbf{8.0} & --- \\
DAMPE J1044.7-5735 & J1044.4-5737 (PSR J1044-5737) & PLEC & 63.8 & 5.0 & \textbf{7.7} & --- \\
DAMPE J1231.2-1411 & J1231.1-1412 (PSR J1231-1411) & PLEC & 179.1 & 5.8 & \textbf{7.0} & --- \\
DAMPE J0449.4-4348 & J0449.4-4350 (PKS 0447-439) & PLEC & 761.3 & 4.1 & \textbf{6.6} & --- \\
DAMPE J2021.0+3651 & J2021.1+3651 (PSR J2021+3651) & LP & 583.6 & \textbf{6.1} & 5.1 & --- \\
DAMPE J2202.8+4214 & J2202.7+4216 (BL Lac) & LP & 1999.3 & \textbf{5.9} & 4.8 & --- \\
DAMPE J2303.0+4446 & J2302.7+4443 (PSR J2302+4442) & PLEC & 107.0 & 3.2 & \textbf{5.5} & --- \\
DAMPE J1413.7-6203 & J1413.5-6205 (PSR J1413-6205) & LP & 117.2 & \textbf{5.4} & 5.3 & --- \\
DAMPE J0348.8-2750 & J0348.6-2749 (PKS 0346-27) & PLEC & 570.7 & 4.0 & \textbf{5.3} & --- \\
DAMPE J1310.7+3220 & J1310.5+3221 (OP 313) & PLEC & 1112.5 & 2.7 & \textbf{4.8} & --- \\
DAMPE J0614.0-3328 & J0614.1-3329 (PSR J0614-3329) & PLEC & 497.0 & 4.5 & \textbf{4.6} & --- \\
DAMPE J2158.9-3013 & J2158.8-3013 (PKS 2155-304) & PLEC & 795.8 & 1.2 & \textbf{4.6} & --- \\
DAMPE J1555.8+1112 & J1555.7+1111 (PG 1553+113) & PLEC & 730.3 & 4.3 & \textbf{4.4} & --- \\
DAMPE J1312.3-3434 & J1311.7-3430 (PSR J1311-3430) & LP & 62.9 & \textbf{4.1} & 0.7 & --- \\
\enddata
\end{deluxetable*}

\subsection{Sources with Extended Counterparts} \label{sec:extsrc}

The extended nature of these sources can also be tested directly, and the test can be applied to every catalog source with an extended 4FGL-DR4 counterpart irrespective of the curvature selection, twelve in total.
The per-source response maps delivered with the analysis assume a point-like morphology, so we convolved each 4FGL-DR4 template (a spatial map, a radial Gaussian or a radial disk) with the DAMPE exposure and energy-dependent point-spread function and compared it with a point source placed at the same position, treated in exactly the same way.
The position is fixed in both models, so the two morphologies have the same positional freedom, and the preference for the extended description is measured by the total-likelihood difference $\Delta{\rm TS}_{\rm ext}=2\,\Delta\ln L$ with every other source of the region of interest left free; the results are given in Table~\ref{tab:extsig}.
Eight of the twelve sources are significantly better described by an extended template: Vela~X (J0834.3$-$4542e, $\Delta{\rm TS}_{\rm ext}=2348$), IC~443 (J0617.2$+$2234e, $+103$), Puppis~A (J0822.1$-$4253e, $+78$), HESS~J1841$-$055 (J1840.9$-$0532e, $+31$), J1631.6$-$4756e ($+24$), J1552.9$-$5607e ($+20$), W44 (J1855.9$+$0121e, $+17$) and J1514.2$-$5909e ($+13$).
We conclude that DAMPE resolves the largest of these structures, and that using the templates rather than point sources changes the measured flux of the affected sources, which is why the templates are used throughout; the twelve catalog sources whose 4FGL-DR4 counterpart is spatially extended are marked with a dagger in Tables~\ref{tab:catalog}--\ref{tab:catalogplec}.
\begin{deluxetable*}{l l l rrr r}
\tablecaption{Extendedness of the twelve catalog sources described by an extended 4FGL-DR4 template. Each template was convolved with the DAMPE exposure and energy-dependent point-spread function, and the point-source model was evaluated at the same position, so the two morphologies have the same positional freedom, with every other source of the region of interest left free. All twelve are fitted with a power law. $\Delta$TS$_{\rm ext}$ is the total-likelihood improvement $2\Delta\ln L$ of the extended over the point-source description, i.e. exactly the difference of the two test statistics; positive values are preferred, and those above 9 (bold) are significant at about $3\sigma$.\label{tab:extsig}}
\tablehead{\colhead{DAMPE} & \colhead{4FGL} & \colhead{Template} & \colhead{TS$_{\rm pt}$} & \colhead{TS$_{\rm ext}$} & \colhead{$\Delta$TS$_{\rm ext}$}}
\startdata
DAMPE J0834.6-4539 & J0834.3-4542e (Vela~X) & Map & 2070.7 & 4419.1 & \textbf{+2348.3} \\
DAMPE J0617.1+2231 & J0617.2+2234e (IC~443) & Gauss & 87.2 & 190.2 & \textbf{+103.0} \\
DAMPE J0823.3-4254 & J0822.1-4253e (Puppis~A) & Map & 43.2 & 121.6 & \textbf{+78.4} \\
DAMPE J1839.5-0546 & J1840.9-0532e (HESS J1841$-$055) & Map & 25.4 & 56.2 & \textbf{+30.8} \\
DAMPE J1633.8-4749 & J1631.6-4756e (HESS J1632$-$478) & Disk & 33.6 & 57.1 & \textbf{+23.5} \\
DAMPE J1553.1-5613 & J1552.9-5607e (MSH 15$-$56) & Map & 66.8 & 86.6 & \textbf{+19.8} \\
DAMPE J1856.3+0112 & J1855.9+0121e (W44) & Map & 24.7 & 42.6 & \textbf{+17.9} \\
DAMPE J1514.7-5913 & J1514.2-5909e (MSH 15$-$52) & Disk & 50.9 & 63.7 & \textbf{+12.8} \\
DAMPE J1805.1-2142 & J1805.6-2136e (W30) & Disk & 28.2 & 34.0 & +5.9 \\
DAMPE J1923.4+1413 & J1923.2+1408e (W51C) & Map & 211.7 & 217.6 & +5.9 \\
DAMPE J1834.1-0708 & J1834.1-0706e (SNR G024.7$+$00.6) & Disk & 34.0 & 34.7 & +0.7 \\
DAMPE J0205.4+6455 & J0205.6+6449e (3C~58) & Gauss & 27.8 & 25.0 & -2.8 \\
\enddata
\tablecomments{All twelve sources are classified as supernova remnants or pulsar wind nebulae in the final catalog.}
\end{deluxetable*}

The extended templates also change the significance of the neighboring sources.
We refitted each region with the neighbor removed as well, and in the extended model a neighbor that is not required is one whose removal costs nothing; Table~\ref{tab:extneigh} gives that cost together with the flux the neighbor retains.
Only three neighbors are affected.
In the IC~443 field J0616.5$+$2235 lies $0.15^{\circ}$ from the template center, retains $7\%$ of its cataloged flux and costs $2\Delta\ln L=0.07$ to remove, so in the preferred model it is not a source at all.
Around W44 the neighbors J1856.7$+$0125c and J1857.4$+$0106, at $0.25^{\circ}$ and $0.24^{\circ}$, keep $54\%$ and $47\%$ of their flux and cost $4.5$ and $13.6$: the template takes a substantial fraction of their emission without replacing them.
In the Vela~X field the template absorbs about a quarter of the flux of the Vela pulsar (TS $24116\rightarrow16526$, the flux falling by $6\%$), which remains by far the brightest source of the catalog.
Everywhere else the effect is negligible: of the 16 pairs within $5^{\circ}$ listed in Table~\ref{tab:extneigh}, eleven change by less than three units of TS and all of them lie more than $2^{\circ}$ from their template center, while two gain between three and four units because a template broader than the point spread function leaves less contamination at the target position.
The extended morphology therefore matters only within about one point-spread function of the center of a large template.

\section{Discussion} \label{sec:discussion}

\subsection{Composition of the Catalog}

The catalog contains 421 sources detected above TS $=25$ ($\sim4\sigma$ for four degrees of freedom) between 2\,GeV and 814\,GeV, of which 312 (74\%) are active galactic nuclei, 70 (17\%) pulsars, 16 supernova remnants or pulsar wind nebulae, six binaries, two globular clusters and the Galactic Center.
Only 14 sources (3\%) remain unassociated, and three of them have no counterpart within $0.2^{\circ}$ in either 4FGL-DR4 or the 16-year Fermi-LAT catalog, hereafter FL16Y~\citep{2026FL16Y}; the other eleven carry the unassociated classification of their Fermi counterpart.
This fraction is similar to that of the 4FGL-DR4 catalog~\citep{2023arXiv230712546B} and much smaller than in the earlier hard-spectrum catalogs~\citep{2016ApJS..222....5A,2017ApJS..232...18A}, which reflects the deeper exposures and the better angular resolution now available in the GeV--TeV band.
The concentration toward the Galactic plane is modest: 103 sources (24\%) lie within $|b|<10^{\circ}$ and 221 (52\%) within $|b|<30^{\circ}$, so the catalog is dominated by the isotropic high-latitude population of blazars rather than by Galactic emission.
Of the 417 sources with a 4FGL-DR4 counterpart within $0.2^{\circ}$, twelve are associated with a spatially extended Fermi source and are discussed in Section~\ref{sec:extsrc}; the positions of the 417 agree with the Fermi positions to a median offset of $0.058^{\circ}$, and the band photon indices agree to a median difference of $0.01$ (medians of $2.42$ and $2.41$), so the two analyses are measuring the same objects with comparable accuracy.

\subsection{The Two Searches and the Origin of the Two Subsamples}

Eight sources enter the catalog only through the blind search, and three of them have no counterpart at all within $0.2^{\circ}$ in either 4FGL-DR4 or the 16-year Fermi-LAT catalog.
These three are the only genuinely unassociated objects of the catalog: J1057.1$-$4423 (TS $=29.1$), J1705.0$+$3627 (TS $=28.8$) and J2209.6$-$5359 (TS $=26.0$).
They are faint, with integrated fluxes between $0.78$ and $1.71\times10^{-9}$\,ph\,cm$^{-2}$\,s$^{-1}$ against a catalog median of $1.63\times10^{-9}$, and they sit away from the plane, at $|b|=14^{\circ}$ (J1057.1$-$4423), $36^{\circ}$ (J1705.0$+$3627) and $50^{\circ}$ (J2209.6$-$5359), so residual diffuse emission cannot be invoked to explain either their detection or their lack of an identification.
The nearest 4FGL-DR4 entry lies $0.37^{\circ}$ to $2.42^{\circ}$ away in all three cases, and those entries are themselves marginal, with test statistics between 0 and 6, so no seed exists that the seeded analysis could have used.
Their unassociated status is therefore a property of the association procedure rather than of the sources: identifications are inherited from the Fermi catalogs, and an object that these catalogs do not resolve cannot be identified here, however significant its DAMPE detection.
One of the three stands out spectrally: J1057.1$-$4423 has $\Gamma=7.42\pm2.05$, the softest index of the catalog and the only one above five, and the value is stable, since fits started at indices between $1.5$ and $6$ all converge to $\Gamma=7.42$--$7.46$, with a change in test statistic below $0.1$ and the index does not reach the bound of the fit at $10$.

The other four blind-only sources do have a 4FGL-DR4 counterpart, at separations between $0.04^{\circ}$ and $0.19^{\circ}$, but their seed does not survive the seeded analysis.
Table~\ref{tab:origin} gives for each of them the stage at which this happens and the test statistic there: 13.2 and 14.9 in the multi-source region fit, below the cut of $16$, for J1031.4$+$7431 and J1642.3$-$5311, and 23.7 and 24.6 in the final positional and spectral fit, below $25$, for J0433.8$-$6032 and J0205.0$+$7232.
The blind search recovers the same four sources at 36.6, 25.8, 26.1 and 25.2 in the corresponding stage, so the difference is a property of the model rather than a fluctuation of the data.
The blind model contains only the peaks that the data themselves produce, and in these fields that set is smaller than the 4FGL-DR4 source list of the seeded region fit, so the same emission is assigned to the target.

The eighth blind-only source, J1713.0$-$0501, shows that the association step is limited by the Fermi catalog used rather than by the data.
It has no 4FGL-DR4 entry within $0.2^{\circ}$, the nearest one lying $0.358^{\circ}$ away, but the 16-year Fermi-LAT catalog places a source, FL16Y J1712.9$-$0503, $0.0595^{\circ}$ from the DAMPE position, i.e. $1.2\sigma$ given its $95\%$ containment radius of $0.048^{\circ}$, with TS $=132.7$, a power-law index of $2.58$ and an association with the radio source PMN~J1712$-$0501 (class \texttt{bcu}, Bayes probability 0.97).
The 4FGL-DR4 entry that described this emission no longer exists in the 16-year catalog, which instead locates the source on the DAMPE position: the two catalogs differ because the emission is strongly variable (variability index 132), not because the two analyses disagree on the sky.
We therefore classify J1713.0$-$0501 as an active galactic nucleus associated with the 16-year counterpart, which is the origin of the one entry of Table~\ref{tab:catalog} that does not come from 4FGL-DR4.

The fifty-two sources found only through a seed have the opposite character, and their absence from the blind sample has a measurable cause.
They are faint (median test statistic $31.8$, with 70\% below 40), they concentrate toward the plane (43\% at $|b|<10^{\circ}$ against 24\% of the catalog) and their classes follow the Fermi population that seeded them, with 31 active galactic nuclei, 13 pulsars, five remnants or nebulae, two binaries and two unassociated objects.
The cause of their absence can be traced stage by stage.
The blind search starts from a list of 2881 peaks of the significance map above $S=3$, and 43 of the 52 seeded-only sources have no peak within $0.2^{\circ}$, the median distance to the nearest peak being $0.54^{\circ}$; these sources never enter the blind analysis at all.
The other nine do have a peak of their own, and they are lost at the fitting stages.
Four of them pass the peak finder but not the single-source power-law fit, which returns ${\rm TS}=15.8$ (J2311.3$+$3423), $15.1$ (J1921.9$-$1607), $14.6$ (J1254.7$+$6239) and $11.6$ (J1849.4$-$0058), all below the cut of 16, whereas the same objects reach ${\rm TS}=25.4$--$26.2$ once the position is supplied; at their cataloged position the significance map gives $S=3.7$--$4.9$, and the nearest local maximum is displaced by only $0.13^{\circ}$--$0.17^{\circ}$ and belongs to the source itself, so the loss is not caused by a brighter neighbor but by the free-position fit of a faint source on a steep diffuse gradient.
The remaining five do enter a region-of-interest fit and fail there: two reach only ${\rm TS}=15.9$ and $13.8$ and are removed by the cut at 16, and three reach $23.4$, $22.5$ and $18.8$ and are removed by the cut at 25.

\startlongtable
\begin{deluxetable}{l r l}
\tablecaption{\hsize=\dimexpr\textwidth-40pt\relax\sloppy\emergencystretch=3em Origin of the sources that only one of the two searches finds. The numbers in parentheses are angular separations for the first two rows of the upper block and, for the two rows that follow, the test statistic of the 4FGL seed at the cut that removed it, namely TS $>16$ after the PL fit and the multi-source region fit, and TS $>25$ after the final positional and spectral fit; in the lower block they are the test statistic at the cut named by the row label, and
``blind'' there refers to the analysis in which the source is lost, i.e. the blind search.\label{tab:origin}}
\tablehead{\colhead{Sample and reason} & \colhead{$N$} & \colhead{Sources or note}}
\startdata
\multicolumn{3}{c}{\it The 8 sources detected only by the blind search}\\
counterpart only in the 16-year catalog & 1 & \parbox[t]{9.6cm}{\raggedright J1713.0$-$0501: FL16Y J1712.9$-$0503 ($0.059^{\circ}$, TS $=133$)} \\
seed removed by the TS $>16$ cut of the ROI fit & 2 & \parbox[t]{9.6cm}{\raggedright J1031.4$+$7431 (TS $=$ 13.2), J1642.3$-$5311 (TS $=$ 14.9)} \\
seed removed by the TS $>25$ cut of the final fit & 2 & \parbox[t]{9.6cm}{\raggedright J0433.8$-$6032 (TS $=$ 23.7), J0205.0$+$7232 (TS $=$ 24.6)} \\
no counterpart within $0.2^{\circ}$ in 4FGL-DR4 & 3 & \parbox[t]{9.6cm}{\raggedright J1057.1$-$4423 ($0.93^{\circ}$), J2209.6$-$5359 ($0.36^{\circ}$), J1705.0$+$3627 ($2.45^{\circ}$)} \\
\multicolumn{3}{c}{\it The 52 sources detected only through a 4FGL-DR4 seed}\\
no peak of the significance map within $0.2^{\circ}$ & 43 &  \\
removed by the TS $>16$ cut of the blind PL fit & 4 & \parbox[t]{9.6cm}{\raggedright J2311.3$+$3423 (TS $=$ 15.8), J1921.9$-$1607 (TS $=$ 15.1), J1254.7$+$6239 (TS $=$ 14.6), J1849.4$-$0058 (TS $=$ 11.6)} \\
removed by the TS $>16$ cut of the blind ROI fit & 2 & \parbox[t]{9.6cm}{\raggedright J0841.4$-$3556 (TS $=$ 15.9), J1110.0+7136 (TS $=$ 13.8)} \\
removed by the TS $>25$ cut of the blind final fit & 3 & \parbox[t]{9.6cm}{\raggedright J0050.2$-$5751 (TS $=$ 23.4), J1816.7+4508 (TS $=$ 22.5), J0439.7$-$4335 (TS $=$ 18.8)} \\
\enddata

\end{deluxetable}

Table~\ref{tab:origin} collects these results: the upper block classifies the eight blind-only sources by the reason their seeded counterpart is missing, and the lower block gives the stage at which the blind analysis loses each of the 52 seeded-only sources, which is the peak-finding or first-fitting stage in 47 of the 52 cases.
Neither contribution could be obtained from the other analysis alone.

\subsection{Systematic Uncertainties}

The dominant systematic is the Galactic diffuse emission, which is modeled with a fixed template whose normalization and spectral index are fitted per region of interest, as described in Section~\ref{sec:method}.
In the inner Galaxy the residual uncertainty of this template is comparable to the flux of a faint source, so both the completeness and the measured fluxes near the plane are uncertain; the sources there are also softer (median $\Gamma=2.70$ at $|b|<10^{\circ}$ against $2.36$ at $|b|>30^{\circ}$), although this trend cannot be attributed to residual diffuse emission alone, because the Galactic population is intrinsically softer.
The choice of region-of-interest model matters near the threshold: re-measuring the whole catalog in a model built from the 421 sources themselves, with the neighbors of the central pixel left free and the outer ones fixed, reproduces the test statistic of the great majority of the sources to better than one unit (median change $0.05$, 82\% of the catalog within $\pm1$ and 92\% within $\pm5$).
The treatment of extended sources is the second systematic and is the more important one for individual objects: describing an extended counterpart by its convolved template rather than as a point source raises the test statistic by $\Delta{\rm TS}_{\rm ext}=103$ for IC~443, $78$ for Puppis~A and $2348$ for Vela~X, and changes the significance of the neighboring sources by up to an order of magnitude (Section~\ref{sec:extsrc}, Tables~\ref{tab:extsig} and~\ref{tab:extneigh}).
A third source of uncertainty is the point-spread function, which enters both the source detection and the extendedness test; its calibration is described in the companion paper, and refining the template sampling from nside $=256$ to nside $=512$ changes the root-mean-square template radius by less than $20\%$ and leaves the spatial-map templates essentially unchanged, so the extendedness verdict is not sensitive to it.
Finally, the catalog inherits the selection of the 4FGL-DR4 seeds for its associated sources, so a source that is absent from 4FGL-DR4 and too faint for the blind search will also be absent here.

\section{Summary and Future Prospects} \label{sec:summary}

We have presented a catalog of gamma-ray sources obtained with the DArk Matter Particle Explorer from ten years of data taken between January 2016 and January 2026, covering the 2\,GeV--814\,GeV range.
The main results are the following.

\begin{enumerate}

\item The catalog contains 421 sources detected above TS $=25$ ($\sim4\sigma$).
It is the union of a blind search, driven by the local significance of the data and yielding 369 sources, and an analysis seeded from the 4FGL-DR4 catalog, which yields 413; 361 sources are found by both, 8 only by the blind search and 52 only through a seed.
All sources are designated \texttt{DAMPE JHHMM.M$\pm$DDMM} from their fitted J2000 coordinates, and the catalog reports the position, the test statistic, the spectrum normalized at its own pivot energy, and the integral flux of every entry.

\item The catalog is dominated by extragalactic objects at high Galactic latitude: 311 sources (74\%) are active galactic nuclei and only 24\% lie within $|b|<10^{\circ}$.
70 sources (17\%) are pulsars, 16 are supernova remnants or pulsar wind nebulae, six are binaries, two are globular clusters and one is the Galactic Center itself.
Only 14 sources (3\%) remain unassociated, and three of them have no counterpart within $0.2^{\circ}$ in either 4FGL-DR4 or the 16-year Fermi-LAT catalog, so their status reflects the inheritance of identifications from the Fermi catalogs rather than a lack of data.

\item The pulsar nature of seventeen catalog sources is confirmed independently of any spectral modelling, by folding their photons with the 3PC ephemerides and applying the weighted H-test: the peak significance ranges from $5.0\sigma$ to $50.0\sigma$, with Vela and Geminga at $50.0\sigma$ and $41.4\sigma$ and the other fifteen between $5.0\sigma$ and $15.3\sigma$, as listed in Table~\ref{tab:phasefold}.

\item Curvature is tested against the 366 sources whose Fermi-LAT counterpart is not described by a pure power law, and 12 of them require a curved spectrum in the DAMPE data at $\Delta{\rm TS}>9$, with a further 15 in the marginal range $4\le\Delta{\rm TS}\le9$ as well, with $\Delta{\rm TS}>9$.
Ten are super-exponential-cutoff sources and are pulsars or pulsar wind nebulae, including Vela ($\Delta{\rm TS}=232$) and Geminga ($132$).

\item Eight of the twelve sources described by an extended 4FGL-DR4 template are significantly better described by that template than by a point source at the same position.
The extended morphology does not change the measured spectral shape of these objects, but it does change the significance of unresolved neighbors, and only within about one point-spread function of a template center.
Two point-source candidates that earlier stages of the analysis had reported, one from each search, turned out to be the point-like representation of IC~443 and of W44; both are counted once, with their extended counterpart.

\end{enumerate}

Two further developments are within reach of the existing data set.
The energy range above a few hundred GeV is where the difference between hadronic and leptonic emission in supernova remnants becomes visible~\citep{2013Sci...339..807A}, and the extended remnants of this catalog are the natural targets for a dedicated spectral analysis with the full event statistics.
At the other end, the angular resolution of DAMPE improves substantially toward high energy, so a catalog built in energy bins rather than over the whole band would separate the low-energy population, dominated by the Galactic diffuse emission, from the high-energy one, where the point-spread function approaches the shape of the sources themselves.
The three sources without a counterpart in either Fermi catalog, and in particular J1057.1$-$4423 with its very soft spectrum confined below 10\,GeV, call instead for a dedicated low-energy analysis and for counterparts at longer wavelengths.
Both directions would benefit from the larger exposure that the continued operation of the mission is accumulating.

\begin{acknowledgments}
    The DAMPE mission is funded by the strategic priority science and technology projects in space science of Chinese Academy of Sciences.
    In China, the data analysis is supported in part by
    the National Key Research and Development Program of China (No. 2022YFF0503301),
    the National Natural Science Foundation of China (Nos. 12588101, 12220101003, 12003074),
    the Strategic Priority Program on Space Science of Chinese Academy of Sciences (No. E02212A02S),
    the Project for Young Scientists in Basic Research of the Chinese Academy of Sciences (Nos. YSBR-092, YSBR-061),
    the Youth Innovation Promotion Association CAS,
    the New Cornerstone Science Foundation through the XPLORER PRIZE,
    and the Entrepreneurship and Innovation Program of Jiangsu Province.
    In Europe, the activities and the data analysis are supported by
    the Swiss National Science Foundation (SNSF), Switzerland,
    the National Institute for Nuclear Physics (INFN), Italy,
    and the European Research Council (ERC) under the European Union's Horizon 2020 research and innovation program.
\end{acknowledgments}




\appendix

\section{The DAMPE gamma-ray source catalog} \label{app:catalog}

The complete catalog is given in Tables~\ref{tab:catalog}--\ref{tab:catalogplec}: the 409 sources described by a single power law in Table~\ref{tab:catalog}, the 8 log-parabolas in Table~\ref{tab:cataloglp} and the 4 power laws with an exponential cutoff in Table~\ref{tab:catalogplec}.

\clearpage
\vspace*{-4pt}
\startlongtable
\tabletypesize{\fontsize{6.5}{7.6}\selectfont}
\setlength{\tabcolsep}{0.5pt}
\renewcommand{\arraystretch}{0.88}
\setlength{\LTpre}{0pt}
\setlength{\LTpost}{0pt}
\begin{deluxetable*}{cccccccccccc}
\tablecaption{\hsize=\dimexpr\textwidth-40pt\relax\sloppy\emergencystretch=3em The 409 DAMPE catalog sources described by a single power law, sorted by decreasing test statistic. $\Gamma$ is the photon index of the power law. All sources are designated \texttt{DAMPE JHHMM.M$\pm$DDMM} according to their fitted J2000 coordinates. The 4FGL column gives the associated 4FGL-DR4 source when one lies within $0.2^{\circ}$ and ``---'' marks the three sources without any counterpart, while $\Delta\theta$ is the angular offset from that position, and the Assoc.\ column gives the association name of that 4FGL-DR4 source as listed in the catalog.  $l$ and $b$ are Galactic coordinates in degrees, TS is the test statistic of the detection. Each spectrum is normalized at its own pivot energy $E_0$ in GeV, i.e. $N_0$ is the differential flux $dN/dE$ at $E_0$ in units of $10^{-12}$\,ph\,cm$^{-2}$\,s$^{-1}$\,GeV$^{-1}$, and $F$ is the integral photon flux between 2\,GeV and 814\,GeV of the same spectrum in units of $10^{-9}$\,ph\,cm$^{-2}$\,s$^{-1}$. The quoted uncertainties are the $1\sigma$ statistical errors from the Hessian of the likelihood at the best fit. $E_0$ is defined by Eq.~(\ref{eq:pivot}), where the uncertainties of $N_0$ and of the index are uncorrelated. A dagger on the source name marks the sources whose 4FGL-DR4 counterpart is spatially extended; these are represented here by a point source, and the flux of IC~443 is taken from the fit with its extended template (Section~\ref{sec:extsrc}).\label{tab:catalog}}
\tablehead{\colhead{Source} & \colhead{$l$ (deg)} & \colhead{$b$ (deg)} & \colhead{TS} & \colhead{$E_0$} & \colhead{$\Gamma$} & \colhead{$N_0$} & \colhead{$F$} & \colhead{4FGL} & \colhead{$\Delta\theta$} & \colhead{Assoc.} & \colhead{Type}\\\colhead{} & \colhead{} & \colhead{} & \colhead{} & \colhead{(GeV)} & \colhead{} & \colhead{\fontsize{5.4}{6.4}\selectfont\shortstack{($10^{-12}$ ph\\cm$^{-2}$ s$^{-1}$\\GeV$^{-1}$)}} & \colhead{\fontsize{5.4}{6.4}\selectfont\shortstack{($10^{-9}$ ph\\cm$^{-2}$ s$^{-1}$)}} & \colhead{} & \colhead{(deg)} & \colhead{} & \colhead{}}
\startdata
DAMPE J2202.8+4214 & 92.57$\pm$0.009 & -10.47$\pm$0.009 & 1999.4 & 6.3 & 2.31$\pm$0.06 & 1031$\pm$57 & 22.38$\pm$1.25 & 4FGL J2202.7+4216 & 0.041 & BL Lac & AGN \\
DAMPE J1104.4+3811 & 179.90$\pm$0.02 & 65.04$\pm$0.009 & 1971.3 & 10.0 & 1.80$\pm$0.05 & 352.1$\pm$20.3 & 15.78$\pm$0.91 & 4FGL J1104.4+3812 & 0.030 & Mkn 421 & AGN \\
DAMPE J1310.7+3220 & 85.42$\pm$0.12 & 83.32$\pm$0.01 & 1112.5 & 6.4 & 2.27$\pm$0.08 & 641.6$\pm$48.0 & 14.25$\pm$1.07 & 4FGL J1310.5+3221 & 0.031 & OP 313 & AGN \\
DAMPE J0319.8+4130 & 150.57$\pm$0.01 & -13.27$\pm$0.01 & 1107.6 & 6.0 & 2.38$\pm$0.09 & 703.0$\pm$51.7 & 13.91$\pm$1.02 & 4FGL J0319.8+4130 & 0.015 & NGC 1275 & AGN \\
DAMPE J1159.7+2916 & 199.33$\pm$0.07 & 78.41$\pm$0.01 & 1095.2 & 5.1 & 2.59$\pm$0.10 & 1188$\pm$89 & 16.56$\pm$1.24 & 4FGL J1159.5+2914 & 0.035 & Ton 599 & AGN \\
DAMPE J0617.1+2231$^\dagger$ & 189.19$\pm$0.02 & 3.00$\pm$0.02 & 1045.9 & 5.6 & 2.48$\pm$0.08 & 1728$\pm$108 & 30.01$\pm$1.88 & 4FGL J0617.2+2234e & 0.075 & IC 443 & SNR \\
DAMPE J2021.5+4026 & 78.21$\pm$0.01 & 2.08$\pm$0.01 & 987.6 & 4.0 & 3.25$\pm$0.12 & 4443$\pm$273 & 37.15$\pm$2.28 & 4FGL J2021.5+4026 & 0.017 & PSR J2021+4026 & PSR \\
DAMPE J2232.6+1141 & 77.40$\pm$0.02 & -38.61$\pm$0.01 & 934.7 & 4.9 & 2.63$\pm$0.11 & 1363$\pm$107 & 17.94$\pm$1.41 & 4FGL J2232.6+1143 & 0.041 & CTA 102 & AGN \\
\enddata
\tablecomments{J1713.0$-$0501 has no 4FGL-DR4 source within $0.2^{\circ}$: the entry in the 4FGL column is FL16Y J1712.9$-$0503, $0.059^{\circ}$ away with TS $=132.7$ in the 16-year Fermi-LAT catalog, and the source is a variable blazar candidate (Section~\ref{sec:discussion}).}
\end{deluxetable*}
\startlongtable
\tabletypesize{\fontsize{6.0}{7.1}\selectfont}
\setlength{\tabcolsep}{1.0pt}
\renewcommand{\arraystretch}{0.88}
\setlength{\LTpre}{0pt}
\setlength{\LTpost}{0pt}
\begin{deluxetable*}{ccccccccccccc}
\tablecaption{\hsize=\dimexpr\textwidth-40pt\relax\sloppy\emergencystretch=3em The 8 DAMPE catalog sources described by a log-parabola, sorted by decreasing test statistic. The spectrum is $dN/dE \propto$ $(E/E_0)^{-\alpha-\beta\ln(E/E_0)}$, with $E_0$ and $\beta$ given here and $\alpha$ referring to $E_0$. The columns are described in Table~\ref{tab:catalog}.\label{tab:cataloglp}}
\tablehead{\colhead{Source} & \colhead{$l$ (deg)} & \colhead{$b$ (deg)} & \colhead{TS} & \colhead{$E_0$} & \colhead{$\alpha$} & \colhead{$\beta$} & \colhead{$N_0$} & \colhead{$F$} & \colhead{4FGL} & \colhead{$\Delta\theta$} & \colhead{Assoc.} & \colhead{Type}\\\colhead{} & \colhead{} & \colhead{} & \colhead{} & \colhead{(GeV)} & \colhead{} & \colhead{} & \colhead{\fontsize{5.0}{6.0}\selectfont\shortstack{($10^{-12}$ ph\\cm$^{-2}$ s$^{-1}$\\GeV$^{-1}$)}} & \colhead{\fontsize{5.0}{6.0}\selectfont\shortstack{($10^{-9}$ ph\\cm$^{-2}$ s$^{-1}$)}} & \colhead{} & \colhead{(deg)} & \colhead{} & \colhead{}}
\startdata
DAMPE J0835.5-4510 & 263.56$\pm$0.003 & -2.76$\pm$0.003 & 16525.7 & 4.2 & 2.84$\pm$0.04 & 0.54$\pm$0.04 & 54717$\pm$865 & 425.89$\pm$6.73 & J0835.3-4510 & 0.022 & PSR J0835$-$4510 & PSR \\
DAMPE J0633.9+1746 & 195.14$\pm$0.004 & 4.27$\pm$0.004 & 14160.9 & 3.8 & 3.00$\pm$0.06 & 0.78$\pm$0.08 & 46859$\pm$1037 & 281.31$\pm$6.22 & J0633.9+1746 & 0.004 & PSR J0633+1746 & PSR \\
DAMPE J0534.6+2200 & 184.57$\pm$0.007 & -5.78$\pm$0.006 & 4919.9 & 5.1 & 2.52$\pm$0.06 & -0.08$\pm$0.03 & 5400$\pm$203 & 76.56$\pm$2.87 & J0534.5+2200 & 0.013 & PSR J0534+2200 & PSR \\
DAMPE J1836.2+5924 & 88.85$\pm$0.010 & 24.99$\pm$0.009 & 3286.8 & 3.7 & 3.11$\pm$0.12 & 0.95$\pm$0.20 & 6711$\pm$310 & 36.22$\pm$1.67 & J1836.2+5925 & 0.029 & PSR J1836+5925 & PSR \\
DAMPE J0007.0+7303 & 119.66$\pm$0.001 & 10.46$\pm$0.001 & 3022.4 & 4.6 & 2.57$\pm$0.09 & 0.54$\pm$0.11 & 3001$\pm$139 & 27.02$\pm$1.25 & J0007.0+7303 & 0.006 & PSR J0007+7303 & PSR \\
DAMPE J1428.1-4207 & 321.47$\pm$0.010 & 17.25$\pm$0.009 & 1184.7 & 5.0 & 2.34$\pm$0.13 & 0.46$\pm$0.14 & 1580$\pm$117 & 16.83$\pm$1.24 & J1427.9-4206 & 0.025 & PKS 1424$-$41 & AGN \\
DAMPE J0240.6+6112 & 135.69$\pm$0.01 & 1.07$\pm$0.01 & 688.6 & 4.6 & 2.62$\pm$0.17 & 0.56$\pm$0.23 & 1308$\pm$113 & 11.64$\pm$1.01 & J0240.5+6113 & 0.024 & LSI +61 303 & BIN \\
DAMPE J1422.8-6134 & 313.58$\pm$0.05 & -0.68$\pm$0.05 & 39.4 & 4.0 & 1.69$\pm$0.70 & 2.31$\pm$0.98 & 929.8$\pm$208.3 & 3.95$\pm$0.88 & J1422.5-6137 & 0.071 & PSR J1422$-$6138 & PSR \\
\enddata
\end{deluxetable*}
\startlongtable
\tabletypesize{\fontsize{6.0}{7.1}\selectfont}
\setlength{\tabcolsep}{1.0pt}
\renewcommand{\arraystretch}{0.88}
\setlength{\LTpre}{0pt}
\setlength{\LTpost}{0pt}
\begin{deluxetable*}{ccccccccccccc}
\tablecaption{\hsize=\dimexpr\textwidth-40pt\relax\sloppy\emergencystretch=3em The 4 DAMPE catalog sources described by a power law with an exponential cutoff, sorted by decreasing test statistic. The spectrum is $dN/dE \propto$ $(E/E_0)^{-\Gamma_1}\exp(-E/E_{\rm c})$, with $E_0$ and the cutoff energy $E_{\rm c}$ in GeV. The columns are described in Table~\ref{tab:catalog}, with $\Gamma_1$ replacing $\Gamma$.\label{tab:catalogplec}}
\tablehead{\colhead{Source} & \colhead{$l$ (deg)} & \colhead{$b$ (deg)} & \colhead{TS} & \colhead{$E_0$} & \colhead{$\Gamma_1$} & \colhead{$E_{\rm c}$} & \colhead{$N_0$} & \colhead{$F$} & \colhead{4FGL} & \colhead{$\Delta\theta$} & \colhead{Assoc.} & \colhead{Type}\\\colhead{} & \colhead{} & \colhead{} & \colhead{} & \colhead{(GeV)} & \colhead{} & \colhead{(GeV)} & \colhead{\fontsize{5.0}{6.0}\selectfont\shortstack{($10^{-12}$ ph\\cm$^{-2}$ s$^{-1}$\\GeV$^{-1}$)}} & \colhead{\fontsize{5.0}{6.0}\selectfont\shortstack{($10^{-9}$ ph\\cm$^{-2}$ s$^{-1}$)}} & \colhead{} & \colhead{(deg)} & \colhead{} & \colhead{}}
\startdata
DAMPE J1709.8-4430 & 343.10$\pm$0.006 & -2.70$\pm$0.006 & 4127.8 & 4.4 & 2.16$\pm$0.19 & 8.6$\pm$2.1 & 13187$\pm$506 & 72.38$\pm$2.78 & J1709.7-4429 & 0.013 & PSR J1709$-$4429 & PSR \\
DAMPE J0721.8+7121 & 143.98$\pm$0.01 & 28.01$\pm$0.01 & 1103.0 & 6.5 & 1.80$\pm$0.20 & 30.5$\pm$14.4 & 448.5$\pm$35.7 & 6.88$\pm$0.55 & J0721.9+7120 & 0.012 & S5 0716+71 & AGN \\
DAMPE J1809.8-2332 & 7.39$\pm$0.02 & -2.00$\pm$0.02 & 451.1 & 4.3 & 1.48$\pm$0.85 & 4.1$\pm$2.6 & 7196$\pm$716 & 19.43$\pm$1.93 & J1809.8-2332 & 0.003 & PSR J1809$-$2332 & PSR \\
DAMPE J0957.6+5521 & 158.65$\pm$0.01 & 47.94$\pm$0.007 & 392.7 & 5.5 & 1.04$\pm$0.58 & 6.1$\pm$2.7 & 780.8$\pm$101.7 & 3.64$\pm$0.47 & J0957.6+5523 & 0.035 & 4C +55.17 & AGN \\
\enddata
\end{deluxetable*}

\section{Effect of the extended templates on neighboring sources} \label{app:neigh}

Table~\ref{tab:extneigh} lists, for every catalog source that shares a region of interest with an extended source, the test statistic obtained in the two morphologies, together with the angular separation and the corresponding catalog entry.

\begin{deluxetable*}{l c c c l}
\tablecaption{Significance of the catalog sources within $5^{\circ}$ of an extended 4FGL-DR4 source, grouped by that source. TS$_{\rm pt}$ and TS$_{\rm ext}$ are the test statistics of the neighbor when the extended source is described as a point source or by its convolved template, with every other normalization free.\label{tab:extneigh}}
\tablehead{\colhead{Neighbor} & \colhead{Sep. ($^{\circ}$)} & \colhead{TS$_{\rm pt}$} & \colhead{TS$_{\rm ext}$} & \colhead{DAMPE name}}
\startdata
\multicolumn{5}{l}{\textit{4FGL J0617.2+2234e (IC~443)}} \\
4FGL J0616.5+2235 & 0.154 & 19.0 & 0.2 & --- \\
\multicolumn{5}{l}{\textit{4FGL J0834.3-4542e (Vela~X)}} \\
4FGL J0835.3-4510 & 0.548 & 946.1 & 24163.0 & DAMPE J0835.5-4510 \\
\multicolumn{5}{l}{\textit{4FGL J1514.2-5909e (MSH 15$-$52)}} \\
4FGL J1459.5-6053 & 2.527 & 63.0 & 63.0 & DAMPE J1459.1-6052 \\
4FGL J1509.4-5850 & 0.699 & 62.9 & 62.9 & DAMPE J1509.7-5852 \\
\multicolumn{5}{l}{\textit{4FGL J1631.6-4756e (HESS J1632$-$478)}} \\
\enddata
\end{deluxetable*}

\clearpage
\section{Phase-folded profiles of the remaining pulsars} \label{app:phase}

\begin{figure}[htbp]
    \centering
    \includegraphics[width=\textwidth]{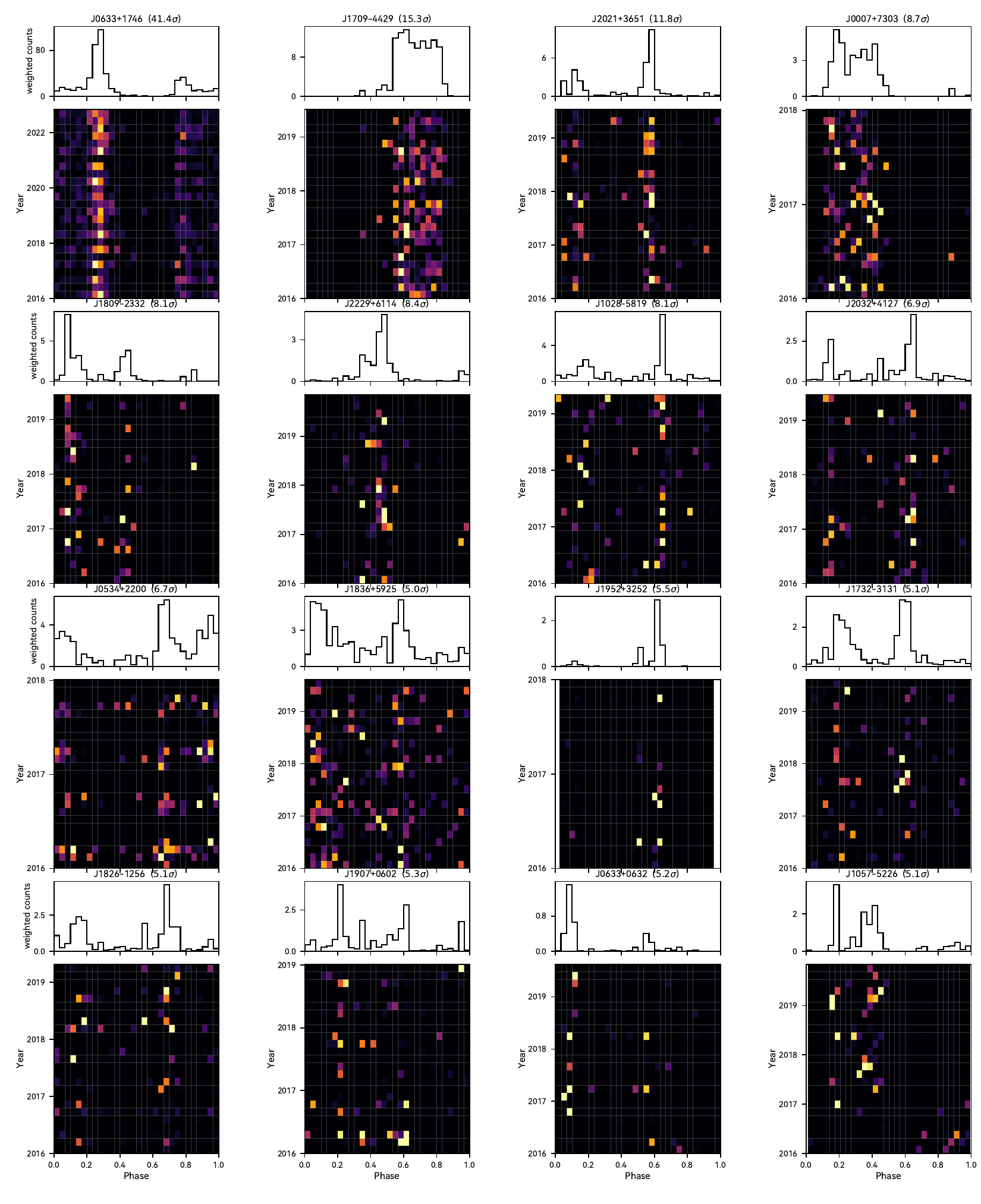}
    \caption{Phaseograms of the sixteen pulsars with $\sigma_{\rm peak}>5\sigma$ other than Vela, in the order of Table~\ref{tab:phasefold}. Each panel shows, from top to bottom, the weighted pulse profile and the phaseogram of the photons within $2^{\circ}$ of the catalog position, weighted with the DAMPE point-spread function and folded with the 3PC ephemeris, with the peak significance quoted in the panel title. The pulsed signal is visible as the vertical band of dark cells. Each panel stops at the end of the ephemeris of that pulsar, and the peak significance quoted in the title is the maximum reached within that interval.}
    \label{fig:phase_grid}
\end{figure}

Figure~\ref{fig:phase_grid} shows, for the other sixteen pulsars of Table~\ref{tab:phasefold}, the same weighted profile and phaseogram as Figure~\ref{fig:phase_vela}a, in the same order, each panel labelled with the peak significance of that source.
As in the main text, the photons are those within $2^{\circ}$ of the catalog position with $E\ge2$\,GeV, weighted with the DAMPE point-spread function and folded with the 3PC ephemeris, and the colour scale gives the summed weight in each phase--year cell of the panel.

\bibliography{sample631}{}
\bibliographystyle{aasjournal}



\end{document}